\pdfoutput=1
\documentclass[11pt,a4paper]{article}
\usepackage[T1]{fontenc}
\usepackage[utf8]{inputenc}
\usepackage{lmodern}
\usepackage[margin=1in]{geometry}
\usepackage{amsmath,amsthm,amssymb,bm,mathrsfs}
\usepackage{graphicx}
\usepackage[svgnames,x11names,table]{xcolor}
\usepackage{tikz}
\usetikzlibrary{arrows.meta}
\usepackage{booktabs,float,makecell,multirow,array}
\usepackage[round]{natbib}
\usepackage[font=small,labelfont=bf]{caption}
\usepackage{microtype}
\usepackage{url}
\usepackage[colorlinks=true,linkcolor=blue,citecolor=blue,urlcolor=blue]{hyperref}
\hypersetup{pdftitle={Personalized Federated Diffusion for Client-Specific Distribution Estimation},pdfauthor={Shuyuan Wu and Jian Huang}}
\theoremstyle{plain}
\newtheorem{theorem}{Theorem}
\newtheorem{proposition}{Proposition}
\newtheorem{corollary}{Corollary}

\newtheorem{assumption}{Condition}
\theoremstyle{definition}
\newtheorem{remark}{Remark}
\numberwithin{equation}{section}
\allowdisplaybreaks[4]
\title{\vspace{-3.2em}\LARGE\bfseries Personalized Federated Diffusion for\\[0.25em] Client-Specific Distribution Estimation\vspace{0.4em}}
\author{\large Shuyuan Wu\textsuperscript{1}\hspace{2.5em}Jian Huang\textsuperscript{2,3,}\thanks{Corresponding author: \href{mailto:j.huang@polyu.edu.hk}{j.huang@polyu.edu.hk}}}
\date{\vspace{-0.4em}\small
\textsuperscript{1}School of Statistics and Data Science, Shanghai University of Finance and Economics\\[0.1em]
\textsuperscript{2}Department of Data Science and AI, The Hong Kong Polytechnic University\\[0.1em]
\textsuperscript{3}Department of Applied Mathematics, The Hong Kong Polytechnic University\vspace{-0.6em}}

\begin{document}
\maketitle
\begin{abstract}
\noindent Federated training allows clients to fit a shared diffusion model while keeping raw data local. However, such a model targets the pooled population distribution, which is inadequate for client-specific generation when client distributions differ. To address this, we study personalized federated diffusion, which formulates client-specific distribution estimation as a conditional diffusion problem using location identity as a pseudo label. A sample-weighted denoising criterion jointly trains a shared backbone and local embeddings. We establish a client-specific oracle inequality that separates target compatibility, pooled estimation, local adaptation and optimization errors, accounting for joint fitting on the same data. For a structured nonparametric model with an unknown shared density, we derive a score bound whose shared term uses the total sample size and whose private term uses the local sample size. Comparison with local-only fitting identifies conditions under which joint training attains a faster rate for each client's total error despite persistent client differences. Under reverse-process assumptions, score bounds yield total variation guarantees with separate initialization, early stopping and sampler errors. Unconditional simulations show lower average discrepancies than local-only diffusion in almost all comparisons. An electrocardiogram study shows lower maximum mean discrepancy and sliced Wasserstein distance in feature space at all five clients.

\end{abstract}

\section{Introduction}
Diffusion models estimate a distribution through its time-dependent score and generate observations by reversing a noise process \citep{sohl2015deep,ho2020denoising,song2020score}. Their successful training typically requires substantial and diverse data \citep{chen2024opportunities}. In applications such as healthcare, observations are distributed across institutions, and privacy, regulatory and data ownership constraints restrict the transfer of raw records for centralized fitting. Small local samples limit the accuracy of estimates for each patient population, while differences in patient characteristics and acquisition protocols make a single unconditioned distribution inadequate for generation at a given location. Federated training shares information through model updates while keeping raw observations local \citep{mcmahan2017communication,kairouz2021advances}. However, without client conditioning, a shared diffusion model trained with sample-weighted denoising losses targets the pooled population distribution. Recovering and sampling from individual client distributions therefore requires a mechanism that distinguishes clients within the shared model. The statistical challenge is to balance the estimation benefit of sharing against the approximation cost of a common representation while retaining each location's generative target.

Personalized federated learning addresses related questions for regression and classification \citep{smith2017federated,li2021ditto,liu2025robust}. These tasks target selected features of a local population, such as a conditional mean or a decision rule. Client-specific generation instead requires estimation of the local population's conditional distribution, supporting sampling, conditional quantiles and prediction sets. This broader target motivates a framework that combines information across locations while representing their distributional differences.

We study personalized federated diffusion (PFD), which treats location identity as an auxiliary condition in a single diffusion model. We assign every observation from location $k$ the pseudo label $Z=k$, constructed from its known source identity, and estimate the conditional score $s(x_t,y,k,t)$ of the noised observation $x_t$ at diffusion time $t$ given covariates $Y=y$ and $Z=k$. With $n_k$ observations at client $k$, $N=\sum_kn_k$ and $\pi_k=n_k/N$, the weighted sum of client denoising losses $\widehat L_k$ is one global empirical criterion, $\widehat L=\sum_k\pi_k\widehat L_k$. A shared backbone and locally retained label embeddings implement this criterion through federated updates. Fixing $Z=k$ and $Y=y$ throughout reverse diffusion selects the corresponding fitted generator. Mixing these generators with weights $\mathbb P(Z=k\mid Y=y)$ targets the pooled conditional distribution. The same formulation thus links global training to client-specific generation at sampling time.

This formulation connects to three personalized diffusion approaches. SPIRE uses client identity tokens with a shared backbone and jointly learned embeddings, and likewise selects a client's distribution through its condition \citep{ozkara2026spire}. It also develops embedding-based adaptation for new clients and theory for two-component Gaussian mixtures. Our development centres on a weighted conditional risk, simultaneous error bounds for all clients, and an explicit nonparametric sharing regime. ADEPT-DGM couples client models through an adaptive hierarchical Bayesian criterion \citep{ozkara2025adept}; here, a shared conditional score model couples the clients through its backbone and location embeddings. VQ-FedDiff uses client-specific vector-quantized conditioning \citep{yoon2025vq}, whereas our representative implementation uses continuously learned location embeddings. These connections motivate analysing how a joint conditional criterion supports information sharing while retaining each location's generative target.

Existing structured diffusion analyses motivate the study of nonparametric guarantees for jointly fitted models. The sharing analyses discussed in Supplementary Section~A.4 concern, among other settings, Gaussian random effects and finite Gaussian mixtures \citep{ozkara2025adept,ozkara2026spire,patel2026personalized}. The central statistical question is when learning shared structure from all locations yields a tighter error bound for a particular client's generation than fitting only that client's data, after accounting for local adaptation and approximation error. Answering this question requires control of a full conditional score and of the error introduced by reverse diffusion. The adaptation cost includes the dependence between the embedding and the backbone learned from the same observations. We study these quantities for jointly trained conditional diffusion models and identify an explicit nonparametric regime in which the shared estimation term depends on the total sample size.

The main contributions are as follows.
\begin{itemize}
\item \textbf{Client-specific guarantees for joint training.}
We derive an oracle inequality that separates target compatibility, pooled estimation, local adaptation and optimization error. Design overlap and score differences give sufficient conditions for compatibility, while network derivatives bound the estimation terms. A comparison criterion identifies when the resulting client bound is tighter than a local-only bound. The local contrast accounts for the dependence between the fitted backbone and embedding. Federated and centralized fitting of PFD share all statistical terms of the oracle inequality and retain their own optimization gaps.

\item \textbf{An explicit nonparametric sharing rate.}
For a structured model with known observed blocks and fixed private centres, we derive approximation and concentration bounds for a jointly fitted constrained softmax score network. Clients share an unknown distribution with a H\"older density and retain distinct locations and private mixture weights, which are learned by their embeddings. Under regularity conditions and for balanced clients, the total error of the joint fit at client $k$ attains the minimax rate $N^{-(2\alpha+2)/(2\alpha+d_s)}+1/n_k$ up to logarithmic factors and optimization error, where $\alpha$ is the smoothness of the shared density and $d_s$ is the shared block dimension. By contrast, the worst-case error of any estimator based on the data of client $k$ alone is at least of order $n_k^{-(2\alpha+2)/(2\alpha+d_s)}$. When the shared distribution also varies across clients, we show that the benefit of joint training for a particular client is governed by a trade-off between the variance reduction from pooling and the bias caused by this variation.

\item \textbf{A conditional formulation for federated generation.}
PFD combines denoising losses, weighted by sample size, into one global criterion for a model conditioned on client identity and covariates. The fitted model supports both personalized and pooled generation, and its samples provide conditional quantiles and prediction sets.

\item \textbf{Generation guarantees and empirical evaluation.}
Under the reverse-process assumptions, score certificates yield generation bounds with separate initialization, early stopping and sampler discrepancies. In the unconditional simulations, PFD has lower mean client-averaged discrepancies than local-only diffusion in almost all comparisons, with pooled discrepancies comparable to those of a centrally trained pooled model. Conditional simulations compare PFD with personalized regression methods on variance estimation, quantile estimation and conformal prediction sets. In the electrocardiogram (ECG) study, PFD has lower average squared maximum mean discrepancy (MMD$^2$) and sliced 1-Wasserstein distance ($W_1$) in feature space at all five clients, and better squared Fr\'echet distance (ECG-FID) and feature coverage at four clients.
\end{itemize}

Section~\ref{sec:methodology} specifies the model and training procedure. Sections~\ref{sec:theory}, \ref{sec:generation}, and~\ref{sec:concrete-sharing} give the joint oracle inequality, the generation comparison, and an explicit nonparametric sharing result, respectively. Sections~\ref{sec:simulation} and~\ref{sec:real-ecg} report simulations and the ECG application, and Section~\ref{sec:conclusion} summarizes the findings and future directions. The Supplementary Material contains implementation details, related work and all proofs.

\section{Methodology}
\label{sec:methodology}

Our objective is to estimate each client's distribution while sharing information across clients through a common conditional diffusion model. Client identity serves as an additional conditioning variable, allowing a shared score network to represent distinct client distributions. We first introduce conditional diffusion and denoising score estimation, then formulate the conditional learning problem and describe its federated implementation.

\subsection{Conditional diffusion preliminaries}

Let $P_0(\cdot\mid y)$, with density $p_0(\cdot\mid y)$, be the conditional law of $X\in\mathbb R^{d_x}$ given $Y=y\in\mathbb R^{d_y}$. Unconditional generation corresponds to degenerate $Y$ and $d_y=0$. Consider the following time-inhomogeneous version of the Ornstein--Uhlenbeck (OU) process \citep{uhlenbeck1930theory}:
\begin{equation}
 \mathrm dX_t=-\beta_tX_t\,\mathrm dt+\sqrt{2\beta_t}\,\mathrm dW_t,
 \qquad X_0\sim P_0(\cdot\mid y),
 \label{eq:OU-forward}
\end{equation}
where $W_t$ is standard Brownian motion and $\beta_t$ is nonnegative and locally integrable, with $\int_0^t\beta_s\,\mathrm ds>0$ for $t>0$. Set $m_t=\exp\{-\int_0^t\beta_s\,\mathrm ds\}$ and $\sigma_t^2=1-m_t^2$. The transition density $q_t(\cdot\mid x_0)$ is Gaussian with mean $m_tx_0$ and covariance $\sigma_t^2I_{d_x}$, giving
\[
 X_t=m_tX_0+\sigma_t\xi,\qquad
 \nabla_x\log q_t(X_t\mid X_0)=-\xi/\sigma_t,
 \qquad \xi\sim\mathcal N(0,I_{d_x}),
\]
with $\xi$ independent of $(X_0,Y)$.

Write $P_t(\cdot\mid y)$ and $p_t(\cdot\mid y)$ for the conditional marginal law and density. Under standard time-reversal conditions \citep{anderson1982reverse,song2020score}, the process defined by
\begin{equation*}
 \mathrm dX_t^{\leftarrow}
 =\bigl[\beta_{T-t}X_t^{\leftarrow}
 +2\beta_{T-t}\nabla_x\log p_{T-t}(X_t^{\leftarrow}\mid y)\bigr]\,\mathrm dt
 +\sqrt{2\beta_{T-t}}\,\mathrm d\bar W_t,
 \qquad X_0^{\leftarrow}\sim P_T(\cdot\mid y)
\end{equation*}
has marginals $P_{T-t}(\cdot\mid y)$, where $\bar W_t$ is Brownian motion in reverse time. In practice, $P_T$ is approximated by $\mathcal N(0,I_{d_x})$ when $m_T$ is small, and the unknown conditional score is estimated from data.

Denoising score matching \citep{vincent2011connection} uses the identity
\[
 \mathbb E[\nabla_x\log q_t(X_t\mid X_0)\mid X_t=x,Y=y]
 =\nabla_x\log p_t(x\mid y).
\]
For i.i.d.\ observations $\{(x_j,y_j)\}_{j=1}^N$, a score model $s(x,y,t)$ is fitted by minimizing
\begin{equation}
 \frac1N\sum_{j=1}^N\int_{\tau_N}^T\sigma_t^2\,
 \mathbb E_{X_t\mid X_0=x_j}
 \left[\left\|s(X_t,y_j,t)-\nabla_x\log q_t(X_t\mid x_j)\right\|_2^2\right]\mathrm dt,
 \label{eq:emp-dsm-plain}
\end{equation}
where $0<\tau_N<T$ is the early stopping cutoff. Replacing the sample average by expectation over $(X_0,Y)$ gives the population risk, minimized by the conditional score. In federated learning, each client's observations remain local and are not directly accessible to the server or other clients. Training therefore cannot be performed by simply pooling all client data to minimize \eqref{eq:emp-dsm-plain} centrally.

\subsection{Personalized federated diffusion (PFD)}
\label{sec:pfd}
PFD provides a framework for personalized federated distribution estimation based on a diffusion model conditioned on client identity.
The system consists of \(K\) clients. Client \(k\) stores \(n_k\ge1\) i.i.d.\ observations
\(\mathcal D_k=\{({x}_{k,j},{y}_{k,j})\}_{j=1}^{n_k}\) from a client distribution \(P_k\), and samples are independent across clients. Let \(N=\sum_{k=1}^K n_k\), set \(\pi_k=n_k/N\), and use \(Z\in[K]\) as an auxiliary client label with \(\mathbb P(Z=k)=\pi_k\). Our goal is to learn the client-specific conditional distribution \(P_{k,0}(\cdot\mid {y})\) of \({X}\mid {Y}={y},Z=k\) for each client \(k\).
A direct approach is to train \(K\) diffusion models separately. This approach preserves personalization, but each client uses only its own data and must learn a full score function locally. Alternatively, standard federated training can fit a single shared diffusion model by aggregating locally computed updates while keeping all observations at their clients. Without client identity as a conditioning variable, the sample-weighted denoising objective targets the pooled population distribution (conditional on any observed covariates), rather than the individual client distributions. Such a model shares information across clients but does not provide a mechanism for selecting a particular client's distribution at generation time. We therefore seek a federated model that combines information sharing with client-specific generation, without transferring raw data.

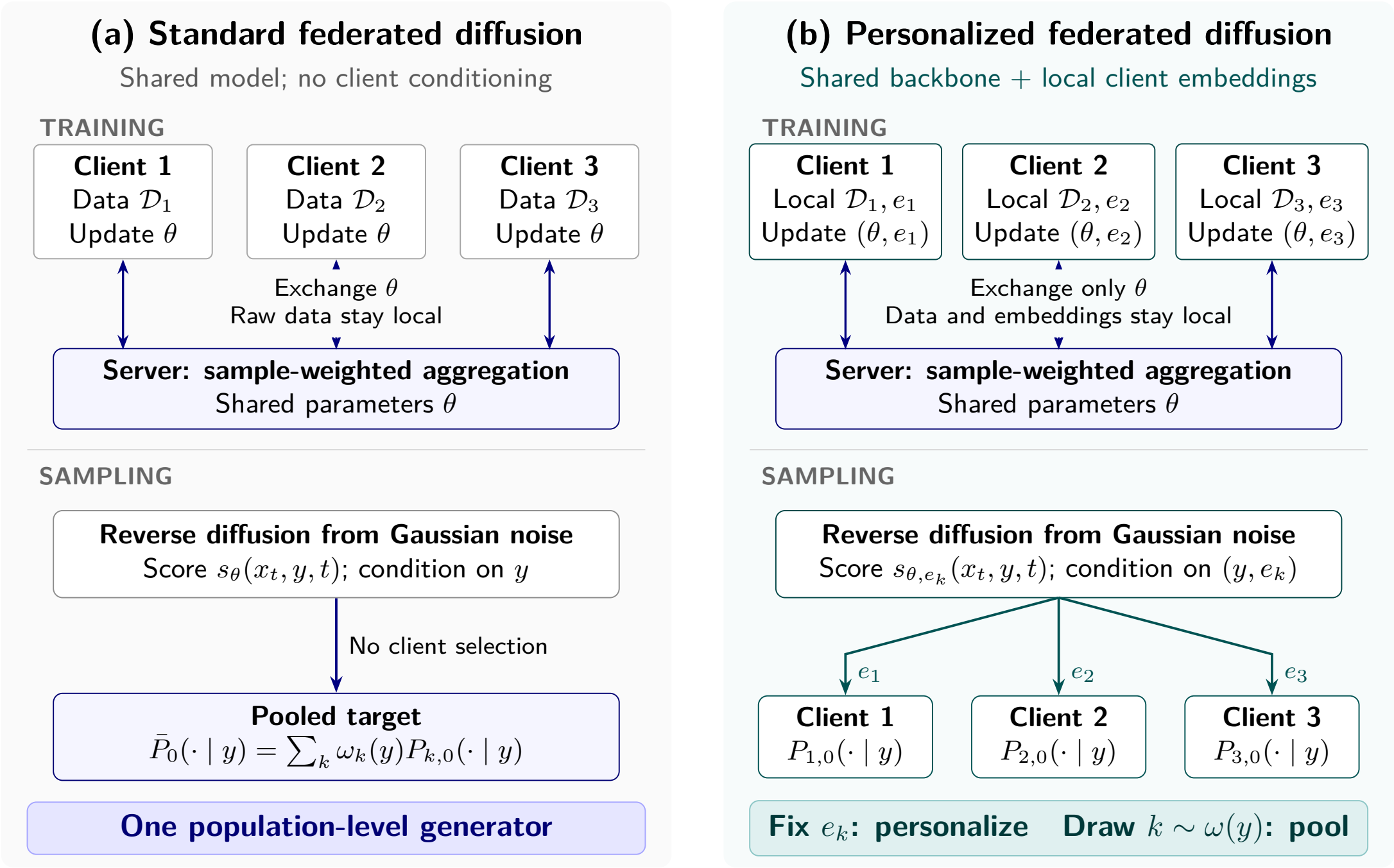
\begin{figure}[t]
\centering
\resizebox{0.92\linewidth}{!}{% Editable comparison; requires tikz and arrows.meta.
\begin{tikzpicture}[x=1cm,y=1cm,
 font=\sffamily\fontsize{9}{11}\selectfont,
 client/.style={draw=black!35,fill=white,rounded corners=2pt,align=center,minimum width=2.05cm,minimum height=1.15cm},
 server/.style={draw=blue!45!black,fill=blue!4,rounded corners=3pt,align=center,minimum width=6.5cm,minimum height=.9cm},
 sampler/.style={draw=black!45,fill=white,rounded corners=3pt,align=center,minimum width=6.5cm,minimum height=1cm},
 target/.style={draw=blue!45!black,fill=blue!4,rounded corners=3pt,align=center,minimum width=2cm,minimum height=.9cm},
 exchange/.style={{Stealth[length=1.7mm]}-{Stealth[length=1.7mm]},draw=blue!50!black,line width=.7pt},
 flow/.style={-{Stealth[length=1.9mm]},draw=blue!50!black,line width=.8pt},
 tinylabel/.style={font=\sffamily\fontsize{8}{9}\selectfont,align=center}]
\path[use as bounding box] (-.1,.3) rectangle (16.1,10.55);
\fill[black!2,rounded corners=4pt] (0,.45) rectangle (7.7,10.4);
\fill[teal!3,rounded corners=4pt] (8.3,.45) rectangle (16,10.4);
\node[font=\sffamily\bfseries\fontsize{11}{13}\selectfont] at (3.85,10) {(a) Standard federated diffusion};
\node[font=\sffamily\bfseries\fontsize{11}{13}\selectfont] at (12.15,10) {(b) Personalized federated diffusion};
\node[text=black!65] at (3.85,9.5) {Shared model; no client conditioning};
\node[text=teal!65!black] at (12.15,9.5) {Shared backbone + local client embeddings};
\foreach \base in {0,8.3}{
 \node[anchor=west,font=\sffamily\bfseries\fontsize{8}{9}\selectfont,text=black!60] at (\base+.3,8.95) {TRAINING};
 \draw[black!15] (\base+.3,5.25) -- (\base+7.4,5.25);
 \node[anchor=west,font=\sffamily\bfseries\fontsize{8}{9}\selectfont,text=black!60] at (\base+.3,4.95) {SAMPLING};
}
\foreach \k/\xx in {1/1.4,2/3.85,3/6.3}{
 \node[client] (s\k) at (\xx,8.1) {\textbf{Client \k}\\Data $\mathcal D_\k$\\Update $\theta$};
}
\foreach \k/\xx in {1/9.7,2/12.15,3/14.6}{
 \node[client,draw=teal!55!black] (p\k) at (\xx,8.1) {\textbf{Client \k}\\Local $\mathcal D_\k,e_\k$\\Update $(\theta,e_\k)$};
}
\node[server] (ss) at (3.85,5.95) {\textbf{Server: sample-weighted aggregation}\\Shared parameters $\theta$};
\node[server] (ps) at (12.15,5.95) {\textbf{Server: sample-weighted aggregation}\\Shared parameters $\theta$};
\foreach \k/\xx in {1/1.4,2/3.85,3/6.3}{
 \draw[exchange] (s\k.south) -- (\xx,6.4);
}
\foreach \k/\xx in {1/9.7,2/12.15,3/14.6}{
 \draw[exchange] (p\k.south) -- (\xx,6.4);
}
\node[tinylabel,fill=black!2,inner sep=3pt] at (3.85,6.93) {Exchange $\theta$\\Raw data stay local};
\node[tinylabel,fill=teal!3,inner sep=3pt] at (12.15,6.93) {Exchange only $\theta$\\Data and embeddings stay local};
\node[sampler] (sm) at (3.85,4.05) {\textbf{Reverse diffusion from Gaussian noise}\\Score $s_\theta(x_t,y,t)$; condition on $y$};
\node[sampler,draw=teal!55!black] (pm) at (12.15,4.05) {\textbf{Reverse diffusion from Gaussian noise}\\Score $s_{\theta,e_k}(x_t,y,t)$; condition on $(y,e_k)$};
\node[target,minimum width=6.5cm,minimum height=1cm] (pool) at (3.85,1.95)
 {\textbf{Pooled target}\\$\bar P_0(\cdot\mid y)=\sum_k\omega_k(y)P_{k,0}(\cdot\mid y)$};
\draw[flow] (sm.south) -- node[right,tinylabel] {No client selection} (pool.north);
\foreach \k/\xx in {1/9.7,2/12.15,3/14.6}{
 \node[target,draw=teal!65!black,fill=white] (o\k) at (\xx,1.95) {\textbf{Client \k}\\$P_{\k,0}(\cdot\mid y)$};
 \draw[flow,draw=teal!65!black] (12.15,3.55) -- (\xx,2.9) -- node[right,tinylabel,text=teal!65!black] {$e_\k$} (o\k.north);
}
\node[font=\sffamily\bfseries\fontsize{10}{12}\selectfont,align=center,text=blue!45!black,fill=blue!10,draw=blue!35,rounded corners=3pt,minimum width=7.1cm,minimum height=.6cm,inner sep=4pt] at (3.85,.9) {One population-level generator};
\node[font=\sffamily\bfseries\fontsize{10}{12}\selectfont,align=center,text=teal!45!black,fill=teal!12,draw=teal!45,rounded corners=3pt,minimum width=7.1cm,minimum height=.6cm,inner sep=4pt] at (12.15,.9) {Fix $e_k$: personalize\quad Draw $k\sim\omega(y)$: pool};
\end{tikzpicture}}
\caption[Standard federated diffusion and PFD]{\textbf{Standard federated diffusion and PFD.} Both approaches retain raw observations at their clients and aggregate updates of the shared parameters $\theta$. Without client conditioning, the shared diffusion model targets the pooled conditional distribution. PFD additionally retains a local embedding $e_k$ at each client: fixing this embedding selects that client's generative target, while drawing the client with probability $\omega_k(y)=\mathbb P(Z=k\mid Y=y)$ yields pooled generation. Distribution labels indicate learning targets.}
\label{fig:pfd-standard-comparison}
\end{figure}

Figure~\ref{fig:pfd-standard-comparison} contrasts standard federated diffusion with PFD and previews how client embeddings enable personalized generation.

This construction follows standard conditional diffusion models. In class-conditional diffusion, one trains a conditional score network \(s({x}_t,u,t)\), where \(u\) is a class label, a text prompt, or another conditioning variable. For a fixed \(u\), the target of score matching is the conditional score \(\nabla_{{x}}\log p_t({x}_t\mid u)\). The condition input selects a conditional score function within the shared network \citep{dhariwal2021diffusion,ho2022classifier,fu2024unveil,tang2024conditional}. Training uses data from different conditions, while generation fixes the desired condition.

We use the client identity \(k\) as a discrete condition and study the score function \(s({x}_t,{y},k,t)\), whose target for fixed \(k\) is \(\nabla_{{x}}\log p_{k,t}({x}_t\mid {y})\). Here \(P_{k,t}(\cdot\mid {y})\) and \(p_{k,t}(\cdot\mid {y})\) denote the time-\(t\) conditional distribution and density induced by the forward OU process from \(P_{k,0}(\cdot\mid {y})\), whose density is \(p_{k,0}(\cdot\mid {y})\). Sampling fixes \(k\) in the reverse diffusion, so joint estimation across clients retains a distinct generative target for every client.
Accordingly, the personalized population denoising score matching risk is
$
\int_{\tau_N}^{T}\sigma_t^2
\sum_{k=1}^K\pi_k\,
\mathbb E_{{Y}\mid Z=k}
\mathbb E_{{X}_0\sim P_{k,0}(\cdot\mid{Y})}
\mathbb E_{{X}_t\mid{X}_0}
\big[
\big\|
s({X}_t,{Y},k,t)
-\nabla_{{x}}\log q_t({X}_t\mid{X}_0)
\big\|_2^2
\big]\mathrm dt.
$
Its federated empirical counterpart is
\begin{equation}
\begin{aligned}
\int_{\tau_N}^{T}\sigma_t^2\,
\frac{1}{N}
\sum_{k=1}^K\sum_{j=1}^{n_k}
\mathbb E_{{X}_t\mid{X}_0={x}_{k,j}}
\left[
\left\|
s({X}_t,{y}_{k,j},k,t)
-\nabla_{{x}}\log q_t({X}_t\mid{x}_{k,j})
\right\|_2^2
\right]\mathrm dt.
\end{aligned}
\label{eq:emp-dsm-pfl}
\end{equation}
A single conditional score model consequently shares information across clients while retaining a distinct target distribution for each fixed \(k\).

\subsection{Federated implementation}
\label{sec:representative-realization}
We parameterize the score in \eqref{eq:emp-dsm-pfl} as \(s_{\theta,{e}_k}({x}_t,{y},t)\), where \(\theta\) collects parameters shared across clients and \({e}_k\in\mathbb R^{d_e}\) is a locally retained client embedding. Write the conditional noise predictor as
\(\widehat\xi_{\theta,{e}_k}({x}_t,{y},t)=F_\theta({x}_t,{y},{e}_k,t)\). The score parameterization and denoising loss satisfy
\begin{equation*}
\begin{aligned}
s_{\theta,{e}_k}({x}_t,{y},t)
&=-\frac{1}{\sigma_t}\widehat\xi_{\theta,{e}_k}({x}_t,{y},t),\\
\sigma_t^2
\left\|s_{\theta,{e}_k}({X}_t,{Y},t)
-\nabla_{{x}}\log q_t({X}_t\mid{X}_0)\right\|_2^2
&=
\left\|\widehat\xi_{\theta,{e}_k}({X}_t,{Y},t)-{\xi}\right\|_2^2.
\end{aligned}
\end{equation*} Dividing the integrated objective by $T-\tau_N$ gives the noise prediction criterion with \(t\sim\operatorname{Unif}[\tau_N,T]\):
\begin{equation*}
\begin{aligned}
&\frac{1}{N}\sum_{k=1}^K\sum_{j=1}^{n_k}
\mathbb E_{t,{\xi}}\Big[
\big\|
\widehat\xi_{\theta,{e}_k}
\big(m_t{x}_{k,j}+\sigma_t{\xi},{y}_{k,j},t\big)-{\xi}
\big\|_2^2
\Big],
\end{aligned}
\end{equation*} where \({\xi}\sim\mathcal N({0},{I}_{d_x})\).

At each communication round, client \(k\) evaluates a stochastic local
version of the noise prediction criterion, updates the shared parameters
and its local embedding, and communicates only the updated shared
parameters. The server forms their average weighted by sample size, while
the embeddings and raw observations remain local.
Supplementary Algorithm~A.1 in Section~A.1 gives the explicit training steps with one gradient step per round. Figure~\ref{fig:pfd-standard-comparison} provides the visual overview.

After \(R\) communication rounds, the server holds the shared parameters \(\theta^{(R)}\), while client \(k\) retains its local embedding \({e}_k^{(R)}\). With access to the shared parameters and a client's embedding, one obtains a personalized generator for that client. For a fixed conditioning value
\({y}\), let \(\bar P_0(\cdot\mid {y})\) denote the pooled conditional distribution with density
$
\bar p_0(\cdot\mid {y})=\sum_{k=1}^K \omega_k({y})p_{k,0}(\cdot\mid {y}),
$ with $
\omega_k({y})=\mathbb P(Z=k\mid {Y}={y}).
$
For pooled generation, first draw $k$ from estimated conditional
client weights (Remark~\ref{rem:pooling-weights}) and then run the corresponding fitted
reverse diffusion with \((\theta^{(R)},{e}_k^{(R)})\).
Therefore, in addition to learning the local distributions
\(\{P_{k,0}(\cdot\mid {y})\}_{k=1}^K\), PFD, given estimated weights, yields a global generator for the aggregated population \(\bar P_0(\cdot\mid {y})\), while retaining the fitted generator of each client. 
The experimental optimizer and sampling parameters are specified in Supplementary Sections~A.1 and~A.3.
\begin{remark}[Pooling weights]\label{rem:pooling-weights}
By Bayes' rule, $\omega_k({y})=\pi_kg_k({y})/\sum_{l=1}^K\pi_lg_l({y})$, where $g_k$ is the covariate density at client $k$. These weights can be estimated by a federated $K$-class softmax classifier of $Z$ on ${Y}$ trained with the sample-weighted cross-entropy loss, whose population minimizer over all classifiers is $\omega_k({y})$. Without covariates, $\omega_k=\pi_k$.
\end{remark}

\section{Convergence properties and error analysis}
\label{sec:theory}
The location pseudo label in PFD  makes each client's score a component of one model trained by a weighted global denoising criterion. We analyse this same joint criterion to answer two questions: when federated fitting has the same error bound as centralized fitting of the labelled model, and when information from other locations yields a tighter bound for a specified client than local-only fitting. We first give a joint oracle inequality and sufficient conditions for a local benefit, then connect score estimation to generation, and finally derive an explicit nonparametric example with persistent client heterogeneity. All optimization errors refer to the returned predictor.

Supplementary Table~D.1 summarizes the model notation, error terms, and supplementary complexity and quantile notation. The definitions and assumptions are given in the subsections below; notation specific to the nonparametric example is introduced in Section~\ref{sec:concrete-sharing}.

\subsection{Joint estimation and target compatibility}
\label{sec:joint-nonparametric}
Put $d=d_x$, let $n_k\ge1$, $N=\sum_kn_k$ and $\pi_k=n_k/N$, fix $0<\tau<T<\infty$, and let $t$ be uniform on $[\tau,T]$. All expectations below over $t$ include this normalization. Write $f_{\theta,e}=\widehat\xi_{\theta,e}$ and $f_k=f_{\theta,e_k}$, and for each fixed $t\in[\tau,T]$ define
\[
 f_k^*(x,y,t)=\mathbb E[{\xi}\mid X_t=x,Y=y,Z=k]
 =-\sigma_t\nabla_x\log p_{k,t}(x\mid y).
\]
For a deterministic collection $f=(f_1,\ldots,f_K)$, let $\mathbb E_k$ denote expectation over $(X_0,Y)\sim P_k$ and set
\begin{align*}
 L_k(f)&=\mathbb E_k\mathbb E_{t,{\xi}}
       \|f_k(m_tX_0+\sigma_t{\xi},Y,t)-{\xi}\|^2,\\
 \mathcal E_k(f)&=\frac1{T-\tau}\int_\tau^T\sigma_t^2
 \mathbb E_{Y\mid k}\mathbb E_{X_t\mid Y,k}
 \|s_{f,k}(X_t,Y,t)-\nabla_x\log p_{k,t}(X_t\mid Y)\|^2\,dt,
\end{align*}
where $s_{f,k}=-f_k/\sigma_t$ and $f^*=(f_1^*,\ldots,f_K^*)$. Let $L=\sum_k\pi_kL_k$, $\mathcal E(f)=\sum_k\pi_k\mathcal E_k(f)$, and let $\widehat L$ replace the outer data expectations by the observed sample averages, retaining exact expectations over $t,{\xi}$. Conditional expectation gives the exact identity
\begin{equation*}
 L(f)-L(f^*)=\mathcal E(f).
\end{equation*}
Independent noise draws in successive rounds do not increase the number $N$ of independent original observations.

Let $W=(X_t,Y,t)$, let $\nu_k$ denote its law at client $k$ with uniform diffusion time, and set $\bar\nu=\sum_k\pi_k\nu_k$. We use $\|u\|_k^2=\int\|u(w)\|^2\,d\nu_k(w)$ and the analogous notation $\|u\|_{\bar\nu}^2$. These norms measure prediction error. All predictors and integrated losses are jointly measurable in parameters and observations, and the fitted parameters are measurable functions of the data and training randomness. We assume measurable empirical and population infima and suprema of the loss and contrast processes; pointwise separable classes with integrable envelopes suffice.
Let $\mathcal T$ and $\mathcal U_k$ be nonempty deterministic parameter sets, and let
$\mathcal F=\{(f_{\theta,e_1},\ldots,f_{\theta,e_K}):\theta\in\mathcal T,\ e_k\in\mathcal U_k\}$ denote the resulting class of jointly admissible noise predictors. Parameters producing identical predictions are identified for statistical complexity calculations. The parameter sets may be localized by deterministic norm bounds. If the returned network lies in these sets only on an event of probability at least $1-\zeta_{\rm loc}$ for some $\zeta_{\rm loc}\in[0,1)$, all statements below are intersected with that event and their failure probabilities increase by $\zeta_{\rm loc}$.
For $O=(X_0,Y)$, use the original integrated loss
\[
 \ell_{k,\theta,e}(O)=\mathbb E_{t,{\xi}}
 \|f_{\theta,e}(m_tX_0+\sigma_t{\xi},Y,t)-{\xi}\|^2.
\]
Write $L_k=P_k\ell_k$ and $\widehat L_k=P_{k,n_k}\ell_k$, where $P_{k,n_k}$ averages over the observations $O_{ki}$ $(1\le i\le n_k)$ of client $k$, and $L=\sum_k\pi_kL_k$, $\widehat L=\sum_k\pi_k\widehat L_k$. Let $L_k^*$ be the Bayes denoising risk; the exact regression identity gives $L_k(f)-L_k^*=\mathcal E_k(f)$ whenever these risks are finite. Let $\widehat\theta$ and $\widehat e=(\widehat e_1,\ldots,\widehat e_K)$ be the returned parameters, and define
\begin{align}
 r_k(\theta)
 &=\inf_{e\in\mathcal U_k}\bigl\{L_k(\theta,e)-L_k^*\bigr\},\qquad
 \bar r(\theta) =\sum_{k=1}^K\pi_k r_k(\theta), \qquad
 A_{\mathcal F}
 =\inf_{\theta\in\mathcal T}\bar r(\theta),\nonumber \\
 \delta_0
 &=\widehat L(\widehat\theta,\widehat e)
   -\inf_{\substack{\theta\in\mathcal T\\ e\in\prod_{l=1}^K\mathcal U_l}}
      \widehat L(\theta,e),\qquad
 \delta_k =\widehat L_k(\widehat\theta,\widehat e_k)
   -\inf_{e\in\mathcal U_k}\widehat L_k(\widehat\theta,e).
   \label{eq:profile-definitions}
\end{align}
Here $r_k(\theta)$ profiles out the client embedding, $\bar r(\theta)$ is its weighted average, and $A_{\mathcal F}$ is the joint approximation error. The global gap $\delta_0$ allows both the shared parameter and all embeddings to vary, whereas $\delta_k$ measures the local embedding gap with the shared parameter fixed at $\widehat\theta$. Both gaps use the integrated empirical loss on the same data. The returned predictor can be taken to be the exponential moving average (EMA) network used for sampling whenever that network belongs to $\mathcal F$. The product embedding domain gives
$0\le\delta_k\le\delta_0/\pi_k$.

\begin{assumption}[Loss complexity and target compatibility]\label{ass:joint-model}\leavevmode\par
\begin{enumerate}
\renewcommand{\labelenumi}{(\roman{enumi})}
\item \textbf{Finite risks and population minimizers.} All risks above are finite, and for each $k,\theta$ there is a deterministic measurable population minimizer $e_k^\star(\theta)$ attaining $r_k(\theta)$; the version for approximate minimizers is specified after Theorem~\ref{thm:joint-client}. Define the profiled loss contrast
\[
 D_{k,\theta,e}(O)=\ell_{k,\theta,e}(O)
                  -\ell_{k,\theta,e_k^\star(\theta)}(O).
\]
\item \textbf{Uniform deviation bounds.} For $0<\zeta<1$ and finite nonnegative bounds $U_0,U_k$, on a common event of probability at least $1-\zeta$,
\begin{align*}
 \sup_{f\in\mathcal F}|(\widehat L-L)(f)|&\le U_0,\\
 \sup_{\theta,e}|(P_{k,n_k}-P_k)D_{k,\theta,e}|&\le U_k
                 \quad\hbox{for all }k.
\end{align*}
\item \textbf{Target compatibility.} For a target client $k$ and all $\theta\in\mathcal T$,
\begin{equation}
 r_k(\theta)\le b_k+\chi_k\bar r(\theta),\qquad b_k\ge0,\quad\chi_k\ge0.
 \label{eq:profile-transfer}
\end{equation}
The constants $b_k,\chi_k$ are finite and deterministic and may depend on the selected model class.
\end{enumerate}
\end{assumption}
Condition~\eqref{eq:profile-transfer} concerns the quality of a representation after optimizing its local embedding. The trivial choice is $b_k=0$, $\chi_k=1/\pi_k$; useful sharing needs a materially smaller factor or an acceptable slack. Condition~\eqref{eq:profile-transfer} has the same form as the task diversity condition of \citet{cheng2025provable} for transfer learning with conditional diffusion models, which is compared with our setting in Supplementary Section~A.4. For identical joint client distributions and identical embedding domains, all $r_k$ coincide, so $b_k=0$, $\chi_k=1$ exactly. For heterogeneous clients, the profile relation depends on both design overlap and differences between the conditional targets. Supplementary Section~C.1 gives moment and covering conditions for the uniform deviations.

\begin{theorem}[Joint client oracle]\label{thm:joint-client}
Under Condition~\ref{ass:joint-model}, let the measurable returned predictor $\widehat f$ belong to $\mathcal F$, with finite integrated empirical risk and optimization gaps as defined in \eqref{eq:profile-definitions}. On the common deviation event in Condition~\ref{ass:joint-model}(ii), of probability at least $1-\zeta$, it satisfies, simultaneously for all clients obeying Condition~\ref{ass:joint-model}(iii),
\begin{align}
 \mathcal E(\widehat f)&\le A_{\mathcal F}+2U_0+\delta_0,\nonumber\\
 \mathcal E_k(\widehat f)&\le b_k+
 \chi_k\{A_{\mathcal F}+2U_0+\delta_0\}
          +U_k+\delta_k.
 \label{eq:joint-client-bound}
\end{align}
\end{theorem}
The proof is given in Supplementary Section~B.3.
The client bound has three parts. The braced term bounds the global error of the jointly fitted model, whose estimation part $2U_0$ uses all $N$ observations. The compatibility constants $b_k$ and $\chi_k$ transfer this global error to client $k$, and $U_k+\delta_k$ is the cost of fitting its local embedding. The inequalities hold uniformly over admissible outputs, including those selected using training randomness. Independence is used to establish the deviation event in the subsequent concentration results.
A general bound on the same event is
$\mathcal E_k(\widehat f)\le\{A_{\mathcal F}+2U_0+\delta_0\}/\pi_k$.
Taking the minimum with \eqref{eq:joint-client-bound} gives the sharper certificate. The attained gaps account for stochastic training, regularization and the EMA; statistical rates require control of these gaps. 
If the infimum defining $r_k(\theta)$ is not attained, measurable selectors whose excess risk is within $\eta_k\ge0$ of $r_k(\theta)$ can replace the population minimizers, and the client bound in \eqref{eq:joint-client-bound} gains the additive term $\eta_k$ (Supplementary Section~B.3).

\subsection{Centralized comparison}
\begin{corollary}[The same statistical certificate under centralized fitting]\label{cor:centralized-equivalence}
Assume Condition~\ref{ass:joint-model} for the common deterministic class $\mathcal F$. Consider centralized and federated fitting of this same conditional class to the same labelled observations, with the same loss integrated exactly over diffusion time and Gaussian noise. Both procedures return measurable predictors in $\mathcal F$ with finite integrated empirical risks and gaps as in \eqref{eq:profile-definitions}. The centralized objective is
\begin{equation*}
 \widehat L_{\rm C}(\theta,e)=N^{-1}\sum_{k,i}\ell_{k,\theta,e_k}(O_{ki})
 =\sum_k\pi_k\widehat L_k(\theta,e_k)=\widehat L(\theta,e).
\end{equation*}
On the common event in Condition~\ref{ass:joint-model}(ii), of probability at least $1-\zeta$, both centralized and federated outputs satisfy \eqref{eq:joint-client-bound} simultaneously for the target clients in Condition~\ref{ass:joint-model}(iii), with the same $A_{\mathcal F},U_0,U_k,b_k,\chi_k$ and their own optimization gaps. Equal bounds on these gaps give equal error certificates; attained global empirical minima have all gaps zero.

\end{corollary}
This identity shows that federated and centralized fitting of PFD share all statistical terms of the bound and retain their own optimization gaps. The proof is given in Supplementary Section~B.6.
The version for approximate minimizers adds the same tolerance $\eta_k$ for both procedures. The localization convention in Section~\ref{sec:joint-nonparametric} applies to their joint class-membership event.

\subsection{Conditions for a benefit to individual clients}
\label{sec:explicit-certificates}
Section~\ref{sec:joint-nonparametric} expresses a client's estimation error in terms of target compatibility, pooled estimation and local adaptation costs. To assess the benefit of data from other locations, we first give sufficient conditions for target compatibility in terms of overlap between client designs and differences between their conditional scores. We then compare the joint oracle bound with a local-only certificate, identifying when the reduction in estimation error outweighs target mismatch, adaptation and optimization costs.

Recall that $\nu_k$ is the law of $(X_t,Y,t)$ at client $k$ with $t\sim\mathrm{Unif}[\tau,T]$, $f_k^*$ is the optimal noise predictor for client $k$, and $\|g\|_k^2=\int\|g(w)\|^2\,d\nu_k(w)$.

\begin{assumption}[Design overlap and finite score mismatch]\label{ass:design-overlap-score}\leavevmode\par
For a target $k$ and every source $l\in\{1,\ldots,K\}$, including $l=k$, there exists a finite constant $c_{kl}>0$ such that
\begin{equation*}
 \nu_k\le c_{kl}\nu_l,\qquad
 h_{kl}^2:=\|f_k^*-f_l^*\|_k^2<\infty.
\end{equation*}
\end{assumption}
Here $\nu_k\le c_{kl}\nu_l$ means that $\nu_k(A)\le c_{kl}\nu_l(A)$ for every measurable set $A$: source client $l$ covers every region with positive probability under target client $k$, with the target probability at most $c_{kl}$ times the source probability.

\begin{proposition}[Compatibility from design overlap and score differences]\label{prop:explicit-profile}
Suppose all clients use the same nonempty embedding domain $\mathcal U_l=\mathcal U$ and the same map $f_{\theta,e}$, all population risks $L_l(\theta,e)$ are finite, and Condition~\ref{ass:design-overlap-score} holds for target $k$. Attainment of the profile infima is not required.
For any $u>0$, the compatibility inequality \eqref{eq:profile-transfer} holds for every $\theta\in\mathcal T$ with
\begin{equation}
 \chi_k=(1+u)\Bigl(\sum_{l=1}^K\frac{\pi_l}{c_{kl}}\Bigr)^{-1},\qquad
 b_k=(1+u^{-1})\Bigl(\sum_{l=1}^K\frac{\pi_l}{c_{kl}}\Bigr)^{-1}\sum_{l=1}^K\frac{\pi_l}{c_{kl}}h_{kl}^2.
 \label{eq:explicit-profile-constants}
\end{equation}
A sufficient condition for the design domination $\nu_k\le c_{kl}\nu_l$ in Condition~\ref{ass:design-overlap-score} is
$P_k\le c_{kl}P_l$; the common OU kernel preserves this domination. Moreover,
\begin{equation*}
 h_{kl}^2=\frac1{T-\tau}\int_\tau^T\sigma_t^2
 \mathbb E_{Y\mid k,X_t\mid Y,k}
 \left\|\nabla_x\log\frac{p_{k,t}(X_t\mid Y)}{p_{l,t}(X_t\mid Y)}\right\|^2dt.
\end{equation*}
\end{proposition}
The proof is given in Supplementary Section~B.4. \citet{cheng2025provable} give a related sufficient condition based on density ratios.
In \eqref{eq:explicit-profile-constants}, $\chi_k$ is bounded uniformly in the number of clients whenever the pairwise domination constants are. In a mixture with common component densities and positive weights $w_{km}$ of component $m$ at client $k$, one may choose $c_{kl}=\max_m w_{km}/w_{lm}$ for the original unconditional laws. Thus the design overlap constant is directly computable for the pinwheel experiment in Section~\ref{sec:unconditional}, with the score mismatch term retained in $b_k$.

\paragraph{When the local certificate improves.}
Suppose a local-only class has approximation error $A_{L,k}$, uniform loss deviation $U_{L,k}$ and empirical gap $\delta_{L,k}$. Its usual certificate is $A_{L,k}+2U_{L,k}+\delta_{L,k}$. On the intersection of the two deviation events, the joint certificate is strictly tighter whenever
\begin{equation*}
 \underbrace{2U_{L,k}-\bigl(2\chi_kU_0+U_k\bigr)}_{\text{statistical error reduction}}
 >\underbrace{b_k+\chi_k A_{\mathcal F}-A_{L,k}}_{\text{compatibility and approximation}}
 +\underbrace{\chi_k\delta_0+\delta_k-\delta_{L,k}}_{\text{optimization gap difference}}.
\end{equation*}
The left-hand side is the statistical error reduction after accounting for local adaptation, whereas the right-hand side combines the differences in compatibility, approximation and optimization costs. This comparison concerns upper bounds on a common validity event. Supplementary Section~C.2 bounds $U_k$ through network derivatives, including its dependence on the backbone. Supplementary Sections~B.7 and~B.8 derive compatibility, approximation and local complexity bounds for the concrete class in Section~\ref{sec:concrete-sharing}.

\section{From score estimation to generation}
\label{sec:generation}
The preceding bounds quantify how accurately the fitted network estimates a client's diffusion score. This section connects score estimation to generation through a comparison of the true and fitted reverse diffusion processes. The resulting total variation (TV) bound separates score estimation error from terminal initialization, early stopping and sampler discrepancies.

\begin{assumption}[Reverse-process comparison]\label{ass:new-reverse}\leavevmode\par
\begin{enumerate}
\renewcommand{\labelenumi}{(\roman{enumi})}
\item \textbf{Diffusion coefficients.} The diffusion window satisfies $0<\tau<T<\infty$. On $[\tau,T]$, $0<\beta_t\le\beta_+<\infty$ and $\sigma_\tau>0$.
\item \textbf{Reverse stochastic differential equations (SDEs) and change of measure.}
For almost every realization of the training data and training randomness, and for almost every $y$ under the law of $Y$ at client $k$, the true and fitted reverse SDEs are well posed and nonexplosive, with conditional path and endpoint laws measurable in the training realization and $y$.
Initialized respectively from $P_{k,T}(\cdot\mid y)$ and $\gamma_d=\mathcal N(0,I_d)$, their path laws satisfy the Girsanov identity \citep{leonard2012girsanov} from the true law to the fitted law, with terminal relative entropy and drift energy integrable over $Y\mid k$.
\end{enumerate}
\end{assumption}

Let $\widehat Q_{k,\tau}$ be the fitted continuous-time endpoint law and $\widetilde Q_k$ the numerical generator. Let $\operatorname{KL}$ denote the Kullback--Leibler divergence, and define the endpoint error terms
\[
 \varepsilon_{\mathrm{stop},k}(\tau)=\mathbb E_{Y\mid k}\operatorname{TV}(P_{k,0},P_{k,\tau}),\quad
 \varepsilon_{\mathrm{init},k}(T)=\mathbb E_{Y\mid k}\operatorname{KL}(P_{k,T}\|\gamma_d),\quad
 \varepsilon_{\mathrm{sam},k}=\mathbb E_{Y\mid k}\operatorname{TV}(\widehat Q_{k,\tau},\widetilde Q_k).
\]
All distributions inside these expectations are conditional on $Y$; $\varepsilon_{\mathrm{sam},k}$ is the discrepancy between the fitted reverse SDE and the implemented sampler, evaluated for the fitted model. The numerical generator is assumed to define a measurable conditional probability law. Expectations over $Y\mid k$ use the population covariate law with the fitted model held fixed.

\begin{theorem}[Complete generation error bound]\label{thm:new-generation}
Under Condition~\ref{ass:new-reverse} for client $k$, conditional on the training data and training randomness, almost surely,
\begin{equation}
 \mathbb E_{Y\mid k}\operatorname{TV}(P_{k,0},\widetilde Q_k)
 \le \varepsilon_{\mathrm{stop},k}(\tau)+\varepsilon_{\mathrm{sam},k}+
 \sqrt{\frac{\varepsilon_{\mathrm{init},k}(T)+C_{\tau,T}\mathcal E_k(\widehat f)}2},\qquad
 C_{\tau,T}=(T-\tau)\sup_{\tau\le t\le T}\frac{\beta_t}{\sigma_t^2}.
 \label{eq:new-generation}
\end{equation}
If Condition~\ref{ass:new-reverse} holds for every client, the weighted average obeys the same bound with $\varepsilon_{\mathrm{stop},k}(\tau),\varepsilon_{\mathrm{sam},k},\varepsilon_{\mathrm{init},k}(T),\mathcal E_k$ replaced by their averages with weights $\pi_k$. The score terms may be replaced by any applicable joint or client-specific certificate on that certificate's validity event; its additional assumptions and failure probability are retained.
\end{theorem}
The proof is given in Supplementary Section~B.1. 
This result controls generation error averaged over the target client's covariate distribution. For a comparison with local-only fitting at the same diffusion window, the target-dependent initialization and early stopping terms are common. If the sampler discrepancies admit the same upper bound, a tighter client-specific score certificate therefore gives a tighter generation certificate through \eqref{eq:new-generation}.
For the initialization term, if $M_k=\mathbb E_k\|X_0\|^2<\infty$, convexity of relative entropy for the OU Gaussian mixture gives the explicit bound
$\varepsilon_{\mathrm{init},k}(T)\le\tfrac12\{m_T^2M_k+d(\sigma_T^2-1-\log\sigma_T^2)\}$.
The numerical term $\varepsilon_{\mathrm{sam},k}$ depends on the sampler. Exact simulation of the fitted reverse SDE gives $\varepsilon_{\mathrm{sam},k}=0$.
For a time-discretized SDE with maximum step size $\Delta$, Supplementary Section~B.1 gives conditions under which $\varepsilon_{\mathrm{sam},k}=O(\sqrt\Delta)$.

For conditional densities, OU continuity in $L^1$ gives $\varepsilon_{\mathrm{stop},k}(\tau)\to0$ as $\tau\downarrow0$ by dominated convergence. The early stopping rate depends on density regularity. Along a sequence indexed by $N$, allow $\tau=\tau_N$, $T=T_N$ and the model class $\mathcal F_N$ to vary, with corresponding $U_{0,N}$ and $\delta_{0,N}$. Write $\bar\varepsilon_{\mathrm{stop},N},\bar\varepsilon_{\mathrm{sam},N},\bar\varepsilon_{\mathrm{init},N}$ for the averages with weights $\pi_k$. Suppose the oracle and reverse-process conditions hold on events whose total failure probability tends to zero, including the deviation probability $\zeta_N$ and any localization probability $\zeta_{{\rm loc},N}$, that is, $\zeta$ and $\zeta_{\rm loc}$ of Section~\ref{sec:joint-nonparametric} at total sample size $N$. Sufficient conditions for weighted TV consistency in probability are
\[
 \bar\varepsilon_{\mathrm{stop},N}+\bar\varepsilon_{\mathrm{sam},N}+\bar\varepsilon_{\mathrm{init},N}\longrightarrow0,
 \qquad
 C_{\tau_N,T_N}\{A_{\mathcal F_N}+2U_{0,N}+\delta_{0,N}\}
 \longrightarrow0
 \quad\hbox{in probability}.
\]
For a specified client, replace the averaged terms by those for that client and the global score bound by the client certificate. Evaluate all complexity, approximation and optimization quantities at the chosen diffusion window.

In Corollary~\ref{cor:growing-networks} below,
let $\mathcal F_N$ be a deterministic feedforward rectified linear unit (ReLU) architecture with $L_N$ affine layers, maximum width $W_N$ (including input and output), $S_N$ shared parameters and $d_{e,N}$ embedding coordinates per client. Parameters, including embeddings, lie in $[-B_N,B_N]$; input features are deterministically clipped at $R_N$ and output coordinates at $M_N/\sqrt d$, with $B_N,R_N,M_N\ge1$. All these quantities may depend on $N$. The returned predictor belongs to this class, and empirical losses integrate exactly over diffusion time and Gaussian noise.

\begin{corollary}[Growing neural network architectures]\label{cor:growing-networks}
Let $0<\zeta<1$. Assume that the original observations are independent within and across clients and identically distributed within each client. Assume Condition~\ref{ass:joint-model}(i), and Conditions~\ref{ass:joint-model}(iii) and~\ref{ass:new-reverse} for every client.  Set
\begin{align*}
 \mathcal H_N&=L_N\log\{2N(W_N+1)(B_N+1)(R_N+1)(M_N+d+1)\},\\
 u_{0,N}&=C(M_N+\sqrt d)^2
 \sqrt{\frac{(S_N+Kd_{e,N})\mathcal H_N+\log\{2(K+1)/\zeta\}}{N}},\\
 u_{k,N}&=C(M_N+\sqrt d)^2
 \sqrt{\frac{(S_N+d_{e,N})\mathcal H_N+\log\{2(K+1)/\zeta\}}{n_k}},
\end{align*}
where $C$ is a universal constant. With probability at least $1-\zeta$, simultaneously for all clients,
\begin{equation}
\begin{aligned}
 \mathbb E_{Y\mid k}\operatorname{TV}(P_{k,0},\widetilde Q_k)
 &\le \varepsilon_{\mathrm{stop},k}(\tau)+\varepsilon_{\mathrm{sam},k}
\\ &\quad+
 \sqrt{\frac{\varepsilon_{\mathrm{init},k}(T)+C_{\tau,T}
 [b_k+\chi_k\{A_{\mathcal F_N}+2u_{0,N}+\delta_0\}+u_{k,N}+\delta_k]}{2}}.
 \end{aligned}
 \label{eq:architecture-tv}
\end{equation}
\end{corollary}
The proof is given in Supplementary Section~B.2. Uniformity over the class includes outputs selected using training randomness. The conventions for localization and approximate minimizers in Section~\ref{sec:joint-nonparametric} apply, with $\eta_k$ added inside the square brackets in \eqref{eq:architecture-tv}.
For bounded $d,M_N$, polynomially bounded $B_N,R_N,W_N,K$, $L_N=O(\log N)$ and $\zeta=N^{-c}$ ($c>0$),
\[
 u_{0,N}=O\left(\sqrt{\frac{(S_N+Kd_{e,N})\log^2N}{N}}\right),\qquad
 u_{k,N}=O\left(\sqrt{\frac{(S_N+d_{e,N})\log^2N}{n_k}}\right).
\]
For dense networks, $S_N\le L_N(W_N+1)^2$. Thus fixed $K,d_{e,N}$, balanced samples and $W_N^2\log^3N=o(N)$ give vanishing estimation terms; their TV contribution is $O\{(W_N^2\log^3N/N)^{1/4}\}$ when $\chi_k,C_{\tau,T}$ are bounded. Approximation (including clipping), optimization and endpoint errors remain explicit.

\section{A nonparametric model with persistent client differences}
\label{sec:concrete-sharing}
This section derives an error bound for each client under an explicit nonparametric model and score network. The model combines a shared distributional component, estimated from all $N$ observations, with client-specific components, estimated from the corresponding $n_k$ observations. Joint training improves the rate of a client's total error even when differences between clients persist. We then bound the resulting generation error.

\subsection{Nonparametric sharing and the benefit of joint training}
\label{sec:sharing-bound}
For simplicity, the example has no covariates, so $Y$ is degenerate and each client distribution is unconditional. Write $X_0=(A_0,B_0)$, with known observed blocks of dimensions $d_s\ge3$ and $d_p\ge1$. Independently at client $k$,
\begin{equation}
 A_0=\mu_k+U,\quad U\sim G,\qquad
 B_0=c_{J_k}+\sqrt{v_p}Z_p,\quad \mathbb P(J_k=j)=w_{kj},
 \label{eq:mixture-population}
\end{equation}
where $U,J_k,Z_p$ are mutually independent at each client and $Z_p$ is a standard Gaussian vector. The unknown distribution $G$ is common to all clients, whereas the unknown location $\mu_k\in[-R_\mu,R_\mu]^{d_s}$ is specific to client $k$. We assume that $G$ belongs to the class $\mathcal G_\alpha$ of distributions supported on $[-R,R]^{d_s}$ that have a density on $\mathbb R^{d_s}$ whose H\"older norm of order $\alpha\in(0,2]$ is at most a sufficiently large constant. The private centres $c_1,\ldots,c_q\in\mathbb R^{d_p}$ and variance $v_p>0$ are known, $q\ge2$ is fixed, $\|c_j\|\le R_p$, and $w_{kj}\ge\lambda$ for some constants $R,R_\mu,R_p>0$ and $0<\lambda<1/q$.

For a finite centre set $\mathcal C=(z_1,\ldots,z_M)$, logits $\theta$ and a variance $v\ge0$, put $v_t=m_t^2v+\sigma_t^2$ and define the noise predictor
\begin{equation*}
 F_{\mathcal C,v,\theta}(x,t)
 =\frac{\sigma_t}{v_t}\left[x-m_t\sum_{j=1}^M z_j
 \frac{\exp\{\theta_j+m_tx^\top z_j/v_t-m_t^2\|z_j\|^2/(2v_t)\}}
 {\sum_{l=1}^M\exp\{\theta_l+m_tx^\top z_l/v_t-m_t^2\|z_l\|^2/(2v_t)\}}\right].
\end{equation*}
This is the exact noise predictor of a Gaussian mixture with component variance $v$ and weights $\operatorname{softmax}(\theta)$, where $v=0$ gives a discrete distribution on $\mathcal C$. Built from known time-dependent input features, affine logits, softmax aggregation and a linear skip connection, it is a structured instance of the conditional map in Section~\ref{sec:methodology}, with fixed centres and shared or private trainable logits.

Let $\mathcal C_h$ be a regular grid on $[-R,R]^{d_s}$ that includes both endpoints in every coordinate and has mesh $h\asymp N^{-1/2}$ and $M_h\asymp h^{-d_s}$ centres. Set $L_h=\log(M_h/h^2)$ and fit
\begin{equation}
 f_{\theta,e_k}(a,b,t)=
 \big(F_{\mathcal C_h,0,\theta}(a-m_te_{k,s},t),F_{\mathcal C_p,v_p,e_{k,p}}(b,t)\big),
 \quad\theta\in[-L_h,0]^{M_h},
 \label{eq:mixture-joint-network}
\end{equation}
with embedding $e_k=(e_{k,s},e_{k,p})\in[-R_e,R_e]^{d_s}\times[\log\lambda,0]^q$, where $\mathcal C_p=(c_1,\ldots,c_q)$ and $R_e$ is a sufficiently large constant. The shift $m_te_{k,s}$ corresponds to the location $m_t\mu_k$ of the first block of $X_t$ at client $k$. In the first component, the shared logits $\theta$ approximate the common distribution $G$ up to a translation and $e_{k,s}$ learns the corresponding location of client $k$, whereas the second uses local logits $e_{k,p}$ to represent client $k$'s mixture weights. Both the shared logits and the embeddings are updated jointly using the original empirical denoising objective, with the class constraints forming part of this structured estimator. The explicit rate below concerns this constrained softmax class; the experimental networks are covered by the general oracle when its complexity and compatibility conditions hold. For the class \eqref{eq:mixture-joint-network}, let $\delta_0$ and $\delta_k$ be the optimization gaps in \eqref{eq:profile-definitions}, and let the OU schedule of Section~\ref{sec:methodology} satisfy $0<\beta_-\le\beta_t\le\beta_+<\infty$. We establish the following theorem.

\begin{theorem}[Nonparametric sharing with persistent heterogeneity]\label{thm:concrete-mixture}
Assume that original observations from \eqref{eq:mixture-population} with $G\in\mathcal G_\alpha$ are independent within and across clients and identically distributed within each client. Let $T$ be fixed and $\tau\asymp N^{-2/(2\alpha+d_s)}$. There are constants $C$ and $c_0$, independent of $G$ and $K$, such that every joint fit in the class \eqref{eq:mixture-joint-network} satisfies, for all $k$ with $n_k\ge N^{d_s/(2\alpha+d_s)}$,
\begin{equation}
 \mathbb E\,\mathcal E_k(\widehat f)\le C(\log N)^{c_0}\biggl[\underbrace{N^{-\frac{2\alpha+2}{2\alpha+d_s}}+\frac KN}_{\text{shared}}
 +\underbrace{\frac1{n_k}}_{\text{client-specific}}+\mathbb E(\delta_0+\delta_k)\biggr].
 \label{eq:concrete-mixture-bound}
\end{equation}
In contrast, there is a constant $c>0$ such that, for all large $N$, every estimator $\widetilde f_k$ based on the data of client $k$ alone satisfies
\begin{equation*}
 \sup_{G\in\mathcal G_\alpha}\mathbb E\,\mathcal E_k(\widetilde f_k)\ge c\,n_k^{-\frac{2\alpha+2}{2\alpha+d_s}}.
\end{equation*}
\end{theorem}
The proof is given in Supplementary Section~B.9. Theorem~\ref{thm:concrete-mixture} shows that joint training estimates the shared distribution from all $N$ observations, while the client-specific components are estimated from the $n_k$ observations of client $k$. For $K\le n^{2\alpha/d_s}$ balanced clients with $n$ observations each, joint training attains a total error of order $N^{-(2\alpha+2)/(2\alpha+d_s)}+1/n$ up to logarithmic factors and optimization error, whereas any estimator based on one client's data has a worst-case error of at least order $n^{-(2\alpha+2)/(2\alpha+d_s)}$. Joint training thus attains a faster rate when $K$ grows polynomially with $n$, even though the client distributions may differ by fixed amounts. By Supplementary Proposition~B.1, this rate is minimax optimal up to logarithmic factors.

When the shared distribution also varies across clients, pooling can introduce bias, so joint training need not benefit every client. Supplementary Theorem~B.1 shows that, for arbitrary client-specific distributions $G_l$, the bound \eqref{eq:concrete-mixture-bound} increases by at most $C(\log N)^{c_0}\sum_l\pi_l\operatorname{H}^2(G_k,G_l)$, where $\operatorname{H}$ is the Hellinger distance. For balanced clients as above, the improvement over local-only fitting at client $k$ is retained when this term is of smaller order than $n_k^{-(2\alpha+2)/(2\alpha+d_s)}$. With fixed numbers of centres and clients and a fixed window, Supplementary Theorem~B.2 gives the leading terms of the difference between the expected total errors of the joint and local-only fits. To leading order, client $k$ benefits from joint training when the variance reduction $(1/n_k-1/N)C_{\mathrm{shape}}$ exceeds the squared bias, where $C_{\mathrm{shape}}>0$ is common to all clients. In particular, when the shared distribution is the same at all clients, joint training gives every client a strictly smaller expected total error for all large $N$.

\subsection{Endpoint errors in the nonparametric model}
\label{sec:nonparametric-endpoint}
The smoothness of $G$ and the boundedness of its support and of the private centres also control the endpoint terms in Theorem~\ref{thm:new-generation}. Write $b(t)=\int_0^t\beta_s\,\mathrm ds$ and $d=d_s+d_p$. Uniformly over $G$, the client locations and the client weights,
\begin{equation*}
 \varepsilon_{\mathrm{stop},k}(\tau)\le C b(\tau)^{\alpha/2},\qquad
 \varepsilon_{\mathrm{init},k}(T)\le\tfrac12\{m_T^2 M_*+d(-m_T^2-\log(1-m_T^2))\},
\end{equation*}
 where $M_*=d_s(R+R_\mu)^2+R_p^2+d_pv_p$, the first inequality holds for sufficiently small $b(\tau)$ and $C$ depends only on the fixed model bounds. The proof is given in Supplementary Section~B.11. In particular,
\(
 \varepsilon_{\mathrm{stop},k}(\tau)=O(\tau^{\alpha/2}), \sqrt{\varepsilon_{\mathrm{init},k}(T)}=O(e^{-\beta_-T})
 \quad\text{as }\tau\downarrow0,\ T\to\infty.
\)

The structured scores have bounded spatial derivatives and linear growth because their centres are bounded and $\sigma_t\ge\sigma_\tau>0$. For the sampler bound, assume additionally that $\beta$ is Lipschitz on the window $[\tau,T]$. This assumption gives the time regularity required by the SDE discretization argument in Supplementary Section~B.1, yielding $\varepsilon_{\mathrm{sam},k}=O(\sqrt\Delta)$ for that scheme at a given window. It is not required for the score bound in Theorem~\ref{thm:concrete-mixture}.

Consequently, with $T$ a sufficiently large multiple of $\log N$, for which \eqref{eq:concrete-mixture-bound} remains valid, and under Condition~\ref{ass:new-reverse} for the fitted reverse processes, Theorems~\ref{thm:new-generation} and~\ref{thm:concrete-mixture} yield, for $n_k\ge N^{d_s/(2\alpha+d_s)}$, the generation certificate
\begin{equation*}
 \operatorname{TV}(P_{k,0},\widetilde Q_k)\le\varepsilon_{\mathrm{sam},k}
 +O_{\mathbb P}\biggl((\log N)^{c_0}\biggl[N^{-\frac\alpha{2\alpha+d_s}}
 +N^{\frac1{2\alpha+d_s}}\Bigl\{\frac KN+\frac1{n_k}+\mathbb E(\delta_0+\delta_k)\Bigr\}^{1/2}\biggr]\biggr).
\end{equation*}
The first term in the square brackets is the minimax rate for estimating a density of smoothness $\alpha$ in TV from all $N$ observations, up to logarithmic factors. It dominates the terms involving $K/N$ and $1/n_k$ when every client has at least $N^{(2\alpha+2)/(2\alpha+d_s)}$ observations.

\section{Simulation studies}
\label{sec:simulation}
The simulations evaluate client-specific and pooled generation in Swiss roll and pinwheel examples with varying local sample sizes and heterogeneity. Client-specific discrepancies are measured against each client's target and averaged across clients; pooled generation is compared with a centrally trained baseline. Conditional examples assess means, variances, quantiles and prediction sets.

\subsection{Unconditional distribution estimation}
\label{sec:unconditional}

Throughout the simulations, we fix the number of clients at $K=5$ and use the same sample size $n_k=n$ at every client. We first consider two unconditional settings, Examples~1 and~2, which are special cases of the conditional framework.

{\sc 1. Swiss roll distribution.}
For client $k$ ($1 \le k \le K$), draw $U_{kj}\sim \mathrm{Unif}(1.5\pi,4.5\pi)$ and $H_{kj}\sim \mathrm{Unif}(0,10)$, independently, and generate ${X}_{kj}=0.35\{{R}(\phi_k)(U_{kj}\cos U_{kj},\,H_{kj},\,U_{kj}\sin U_{kj})^\top+{\xi}_{kj}\}$ with ${\xi}_{kj}\sim\mathcal N({0},0.04{I}_3)$, where ${R}(\phi_k)=(\cos\phi_k,0,\sin\phi_k;\,0,1,0;\,-\sin\phi_k,0,\cos\phi_k)$.
We set $\phi_{\max}$ to $\pi/6$, $\pi/3$, or $\pi/2$, which correspond to the mild, moderate, and severe heterogeneity regimes, respectively, and take $\phi_k=(k-1)\phi_{\max}/(K-1)$ for $k=1,\ldots,K$.

{\sc 2. Pinwheel mixture.} In this example, all clients share the same five mixture components and differ only in their mixing weights. The components are the five arms of the pinwheel distribution \citep{grathwohl2019ffjord}. To generate an observation from arm $m\in\{1,\ldots,5\}$, let ${f}=(f_1,f_2)^\top=(1+0.3z_1,\,0.1z_2)^\top$ with $z_1,z_2$ independent $\mathcal N(0,1)$, and set ${X}=2\,{R}(\vartheta){f}$, where ${R}(\vartheta)$ denotes the planar rotation by the angle $\vartheta=2\pi(m-1)/5+0.25\exp(f_1)$. Each observation of client $k$ is drawn from arm $m$ with probability $w_{km}$, where ${w}_k=(w_{k1},\ldots,w_{k5})^\top$. We consider three regimes for the mixing weights. In the mild regime, the ${w}_k$ are drawn independently from $\mathrm{Dirichlet}(2\mathbf 1_5)$ and held fixed across repetitions. In the moderate and severe regimes, each client assigns its largest weight to a different arm: the weight vectors of the five clients are the successive cyclic right shifts of $(0.50,0.13,0.13,0.12,0.12)$ and $(0.60,0.13,0.09,0.09,0.09)$, respectively.

For Examples~1--4, numerical diffusion time is normalized to $t\in[0,1]$. We use the OU forward process \eqref{eq:OU-forward} with the linear drift $\beta_t=\beta_{\min}+t(\beta_{\max}-\beta_{\min})$.
Equivalently,
$
m_t=\exp\!\big(-\int_0^t \beta_s\,ds\big)
=\exp\!\Big(-\beta_{\min}t- (\beta_{\max}-\beta_{\min})t^2/2\Big),
$ with $
\sigma_t=\sqrt{1-m_t^2},
$
and we set $\beta_{\min}=0.05$ and $\beta_{\max}=10$. The noised observation is ${X}_t=m_t{X}+\sigma_t{\xi}$, where ${\xi}\sim\mathcal N({0},{I}_{d_x})$, and, in Examples~1 and~2, the noise prediction network is parameterized as
$
\widehat\xi_{\theta,{e}_k}({x}_t,t)=F_\theta({x}_t,{e}_k,t).
$
Here ${e}_k\in\mathbb R^{d_e}$ is the embedding of client $k$ with $d_e=2$ for the Swiss roll and $d_e=32$ for the pinwheel mixture. The map $F_\theta$ is implemented as a multilayer perceptron with input dimension $d_x+d_e+64$ and five hidden layers of widths $[512,512,512,512,256]$, using sigmoid linear unit (SiLU) activations.
Other implementation details are given in the Supplementary Material, Section~A.1.
We evaluate unconditional generation using sliced Wasserstein distance (SWD) and MMD$^2$ with a Gaussian kernel averaged over three bandwidths. The empirical definitions of these metrics are given in the Supplementary Material, Section~A.1.

\begin{figure}[ht]
\centering
\includegraphics[width=\linewidth]{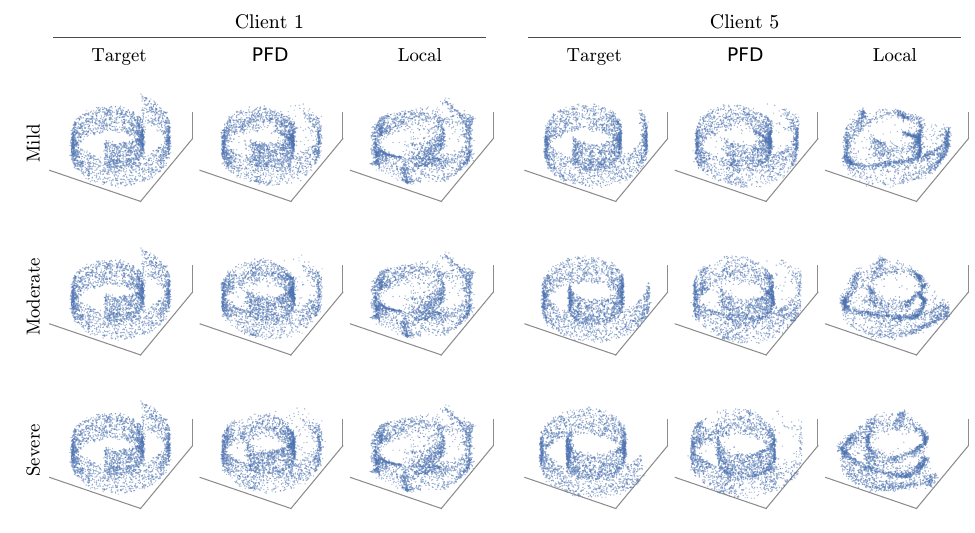}
\caption{Comparison of target, PFD, and Local samples for two clients in the Swiss roll setting, with $n=100$ training observations per client. Columns 1--3 and 4--6 correspond to the two clients, with samples in the listed order. Rows 1--3 show mild, moderate, and severe heterogeneity, respectively.}
\label{fig:vis:local}
\end{figure}

We first evaluate client-specific distribution learning. For each client $k$, we draw $n_{\rm eval}$ target samples from the true client distribution and generate $n_{\rm eval}$ samples from the learned sampler conditioned on client $k$. We compute each metric from these two sample sets and average the result across clients. The \emph{Local} baseline trains a separate diffusion model using only client $k$'s observations and then samples from it. We repeat each experiment 20 times. The numerical results are summarized in Table~\ref{tab:mix_swiss}. Figure~\ref{fig:vis:local} shows Swiss roll samples from two clients at $n=100$ across the three heterogeneity regimes; the remaining Swiss roll and pinwheel mixture comparisons are given in the Supplementary Material, Section~A.2.

\begin{table}[t]
\centering
\caption{Client-specific distribution learning in the Swiss roll and pinwheel mixture experiments. Local trains a separate diffusion model on each client using only its own data, whereas PFD uses a score network common to all clients together with an embedding for each client. Entries report means; the corresponding standard deviations are reported in Supplementary Table~A.1.}
\label{tab:mix_swiss}
\small
\setlength{\tabcolsep}{6.0pt}
\begin{tabular}{lllcccc}
\toprule
Heterogeneity & \(n\) & Method
& \multicolumn{2}{c}{Swiss roll}
& \multicolumn{2}{c}{Pinwheel mixture} \\
\cmidrule(lr){4-5}\cmidrule(lr){6-7}
 & & & SWD $\downarrow$ & \makecell{MMD$^2$ $\downarrow$\\$(\times 10^{-2})$} & SWD $\downarrow$ & \makecell{MMD$^2$ $\downarrow$\\$(\times 10^{-2})$} \\
\midrule
Mild & 100 & Local
& 0.274 & 0.429
& 0.242 & 0.472 \\
 &  & PFD
& \textbf{0.169} & \textbf{0.152}
& \textbf{0.221} & \textbf{0.417} \\
\addlinespace[0.12em]
 & 200 & Local
& 0.221 & 0.273
& 0.168 & 0.228 \\
 &  & PFD
& \textbf{0.146} & \textbf{0.114}
& \textbf{0.158} & \textbf{0.216} \\
\addlinespace[0.12em]
 & 500 & Local
& 0.142 & 0.108
& 0.124 & 0.122 \\
 &  & PFD
& \textbf{0.115} & \textbf{0.067}
& \textbf{0.117} & \textbf{0.113} \\
\addlinespace[0.35em]
\midrule
Moderate & 100 & Local
& 0.275 & 0.429
& 0.239 & 0.489 \\
 &  & PFD
& \textbf{0.189} & \textbf{0.185}
& \textbf{0.216} & \textbf{0.422} \\
\addlinespace[0.12em]
 & 200 & Local
& 0.220 & 0.273
& 0.161 & 0.213 \\
 &  & PFD
& \textbf{0.156} & \textbf{0.125}
& \textbf{0.150} & \textbf{0.197} \\
\addlinespace[0.12em]
 & 500 & Local
& 0.143 & 0.110
& 0.118 & 0.109 \\
 &  & PFD
& \textbf{0.110} & \textbf{0.063}
& \textbf{0.113} & \textbf{0.106} \\
\addlinespace[0.35em]
\midrule
Severe & 100 & Local
& 0.276 & 0.429
& 0.232 & 0.470 \\
 &  & PFD
& \textbf{0.197} & \textbf{0.201}
& \textbf{0.207} & \textbf{0.400} \\
\addlinespace[0.12em]
 & 200 & Local
& 0.220 & 0.272
& 0.159 & 0.213 \\
 &  & PFD
& \textbf{0.153} & \textbf{0.124}
& \textbf{0.150} & \textbf{0.204} \\
\addlinespace[0.12em]
 & 500 & Local
& 0.144 & 0.111
& 0.117 & \textbf{0.108} \\
 &  & PFD
& \textbf{0.116} & \textbf{0.069}
& \textbf{0.114} & 0.110 \\
\bottomrule
\end{tabular}
\end{table}

Table~\ref{tab:mix_swiss} compares PFD and Local across local sample sizes and heterogeneity regimes. PFD has lower mean client-specific discrepancy in almost all reported comparisons. The reductions are generally largest at $n=100$ and become smaller as $n$ grows. These results show an average benefit from sharing across clients, despite differences between client targets.

\begin{figure}[ht]
\centering
\includegraphics[width=0.72\linewidth]{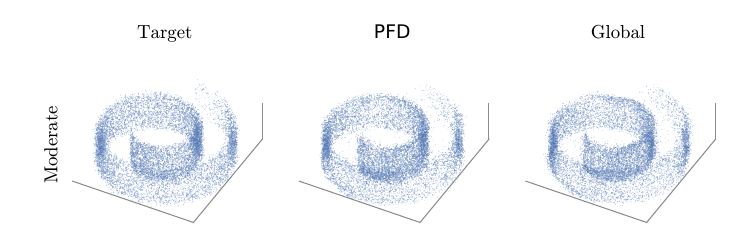}
\caption{Pooled sample comparison for the Swiss roll setting with moderate heterogeneity and $n=200$ training observations per client. Columns show the pooled target distribution, the PFD client mixture generator, and the Global baseline from left to right.}
\label{fig:vis:global-main}
\end{figure}

To generate one pooled sample, we first select $k$ with probability $\pi_k$ and then draw from the diffusion sampler of client $k$. The \emph{Global} baseline trains one diffusion model on the pooled observations. Figure~\ref{fig:vis:global-main} shows a pooled sample comparison; the remaining heterogeneity regimes and the pinwheel mixture comparisons are provided in Supplementary Figure~A.4, Section~A.2.
\begin{table}[t]
\centering
\caption{Pooled distribution generation in the Swiss roll and pinwheel mixture experiments. Global trains a single diffusion model on the pooled dataset, whereas PFD samples from the empirical mixture of the client generators using the learned client embeddings. Entries report means; the corresponding standard deviations are reported in Supplementary Table~A.2.}
\label{tab:gmm_swiss:global}
\small
\setlength{\tabcolsep}{6.0pt}
\begin{tabular}{lllcccc}
\toprule
Heterogeneity & \(n\) & Method
& \multicolumn{2}{c}{Swiss roll}
& \multicolumn{2}{c}{Pinwheel mixture} \\
\cmidrule(lr){4-5}\cmidrule(lr){6-7}
 & & & SWD $\downarrow$ & \makecell{MMD$^2$ $\downarrow$\\$(\times 10^{-2})$} & SWD $\downarrow$ & \makecell{MMD$^2$ $\downarrow$\\$(\times 10^{-2})$} \\
\midrule
Mild & 100 & Global
& 0.121 & 0.077
& 0.109 & 0.095 \\
 &  & PFD
& \textbf{0.116} & \textbf{0.073}
& \textbf{0.107} & \textbf{0.091} \\
\addlinespace[0.12em]
 & 200 & Global
& 0.094 & 0.047
& \textbf{0.077} & \textbf{0.047} \\
 &  & PFD
& \textbf{0.091} & \textbf{0.046}
& 0.080 & 0.050 \\
\addlinespace[0.12em]
 & 500 & Global
& \textbf{0.058} & \textbf{0.017}
& 0.056 & 0.024 \\
 &  & PFD
& 0.061 & 0.020
& \textbf{0.052} & \textbf{0.020} \\
\addlinespace[0.35em]
\midrule
Moderate & 100 & Global
& 0.123 & 0.079
& 0.113 & 0.101 \\
 &  & PFD
& \textbf{0.120} & \textbf{0.076}
& \textbf{0.111} & \textbf{0.097} \\
\addlinespace[0.12em]
 & 200 & Global
& 0.092 & 0.046
& \textbf{0.070} & \textbf{0.039} \\
 &  & PFD
& \textbf{0.089} & \textbf{0.044}
& 0.074 & 0.043 \\
\addlinespace[0.12em]
 & 500 & Global
& \textbf{0.058} & \textbf{0.018}
& 0.053 & 0.021 \\
 &  & PFD
& 0.061 & 0.020
& \textbf{0.051} & \textbf{0.018} \\
\addlinespace[0.35em]
\midrule
Severe & 100 & Global
& 0.126 & 0.084
& 0.105 & 0.085 \\
 &  & PFD
& \textbf{0.122} & \textbf{0.080}
& \textbf{0.104} & \textbf{0.083} \\
\addlinespace[0.12em]
 & 200 & Global
& 0.091 & \textbf{0.043}
& \textbf{0.067} & \textbf{0.032} \\
 &  & PFD
& \textbf{0.088} & \textbf{0.043}
& 0.068 & 0.034 \\
\addlinespace[0.12em]
 & 500 & Global
& \textbf{0.060} & \textbf{0.019}
& 0.050 & 0.018 \\
 &  & PFD
& 0.062 & 0.021
& \textbf{0.047} & \textbf{0.015} \\
\bottomrule
\end{tabular}
\end{table}
Table~\ref{tab:gmm_swiss:global} compares the pooled discrepancies of the PFD client mixture and Global. The mean discrepancies of the two methods differ by at most $0.005$ for SWD and $0.004$ in the table's scaled MMD$^2$ units. Thus, the two methods give comparable pooled discrepancies.
\subsection{Distributional benefits of diffusion}
\label{sec:distributional}

A conditional diffusion sampler yields a predictive distribution for each conditioning input. This enables distributional targets such as conditional variance, quantiles and prediction sets. In contrast, standard personalized federated learning methods for discrimination or regression typically output class probabilities or point estimates, and they do not directly provide a sample-based representation of the predictive distribution. We next illustrate these advantages in Examples~3 and~4.

\noindent{\sc 3. Conditional linear/nonlinear regression.}
We adapt an example from \cite{liu2025robust} as follows. For client $k$ ($1 \le k \le K$), the conditioning variable is ${Y}_{kj}\in\mathbb R^{10}$ with
$
{Y}_{kj} \sim \mathcal N({0},{\Sigma}),$
$
\Sigma_{jj}=0.3,$ $\Sigma_{j\ell}=0.09\ (j\neq \ell).
$
The scalar data variable is generated by either
(i) linear regression: $X_{kj}={Y}_{kj}^\top{\beta}_k+\varepsilon_{kj}$, or (ii) nonlinear regression: $X_{kj}=3\cos\bigl({Y}_{kj}^\top{\beta}_k\bigr)+\varepsilon_{kj}$.
The client-specific regression coefficients are
${\beta}_k=(1,\,3,\,0,\dots,0)^\top$ for $k\le K/2$, and
${\beta}_k=(2,\,3,\,0,\dots,0)^\top$ for $k> K/2$.
Let $s_{kj}=1+0.4\,({Y}_{kj})_1$. Given ${Y}_{kj}$, the standardized residual $\varepsilon_{kj}/s_{kj}$ follows $\mathcal N(0,\sigma_1^2)$ when $k\le K/2$ and $\sigma_2t_5$ when $k>K/2$, where
$
\sigma_1=\bigl(1+0.16\,\Sigma_{11}\bigr)^{-1/2}
$ and $
\sigma_2=\Big[\bigl(1+0.16\,\Sigma_{11}\bigr)5/(5-2)\Big]^{-1/2}.
$

\medskip
\noindent{\sc 4. Conditional mixture regression.}
For client $k$ ($1 \le k \le K$), we generate a two-dimensional conditioning variable
$
{Y}_{kj}\sim \mathrm{Unif}([0,1]^2).
$
Conditional on $({Y}_{kj}={y},Z=k)$, the observation ${X}_{kj}\in\mathbb R^2$ follows a two-component Gaussian mixture:
\[
{X}_{kj}\mid({Y}_{kj}={y},Z=k)
\sim w_{k1}\,\mathcal N(-\mathbf 1_2-{y},\;0.3\,{I}_2)
 + (1-w_{k1})\,\mathcal N(\mathbf 1_2+{y},\;0.3\,{I}_2),
\]
where $w_{k1}=0.6$ for $k\le K/2$ and $w_{k1}=0.4$ for $k>K/2$.

For the conditional data distribution $X\mid({Y}={y},Z=k)$ in Example~3, we evaluate predictive mean squared error (PredMSE), log-ratio conditional variance error (LogVarErr), and coordinatewise conditional $0.25$-quantile error ($\mathrm{QErr}_{0.25}$) using generated samples from the learned conditional sampler. The detailed empirical definitions of these three distributional summary metrics are given in the Supplementary Material, Section~A.1. For both Examples~3 and~4, we evaluate conformal prediction sets as follows:
for each replicate, the training, calibration, and test samples are kept disjoint. Once the conditional sampler is trained, the calibration sample is used to compute the nonconformity quantile, and only the test sample, of size $n_{\rm test}$ per client, is used for the reported coverage and size.
We construct a conformal prediction set $\widehat C_k({y})$ with nominal coverage $90\%$ and report
{
\[
\mathrm{Coverage}
=\frac{1}{K}\sum_{k=1}^K\frac{1}{n_{\rm test}}\sum_{j=1}^{n_{\rm test}}
\mathbb I\{{x}_{k,j}^{\rm test}\in \widehat C_k({y}_{k,j}^{\rm test})\}, \text{ and }
\mathrm{Size}=\frac{1}{K}\sum_{k=1}^K\frac{1}{n_{\rm test}}\sum_{j=1}^{n_{\rm test}}
\operatorname{Vol}_{d_x}\!\bigl(\widehat C_k({y}_{k,j}^{\rm test})\bigr).
\]
}
Here Size is the prediction interval length averaged over clients in Example~3 and the prediction set area averaged over clients and test conditions in Example~4; further details are given in the Supplementary Material, Section~A.1.

We compare PFD with two personalized regression methods in Examples~3 and~4.
Ditto \citep{li2021ditto} is a multitask method that learns a global model together with a personalized model for each client, using a quadratic regularization term to keep local models close to the global one.
PerFL-RSR \citep{liu2025robust} is a parameter-based method for robust sparse regression. It adopts a Huber loss, a sparsity penalty on the coefficients, and a fusion penalty on their differences between clients, and it is optimized via a federated alternating direction method of multipliers.
For PFD in Examples~3 and~4, we use a 16-dimensional client embedding and a score network with five hidden layers of widths $[512,512,512,512,256]$ and SiLU activations. We train with Adam at a learning rate of $10^{-4}$ for $5{,}000$ federated communication rounds.
Reported metrics are averaged over 20 repetitions. The Supplementary Material, Section~A.1, gives further implementation details and the evaluation protocol.

\begin{table}[htbp]
\centering
 \caption{Example~3: Distributional regression evaluation for conditional data distributions $X\mid {Y}={y},Z=k$: predictive mean squared error, log-ratio conditional variance error, conditional $0.25$-quantile error, conformal size, and conformal coverage. Entries report means; the corresponding standard deviations are reported in Supplementary Table~A.3.}
 \label{tab:distributional-regression}
\resizebox{\textwidth}{!}{\begin{tabular}{cccccccccccc}
\toprule
n & Method & \multicolumn{2}{c}{PredMSE $\downarrow$} & \multicolumn{2}{c}{LogVarErr $\downarrow$} & \multicolumn{2}{c}{$\mathrm{QErr}_{0.25}$ $\downarrow$} & \multicolumn{2}{c}{Size $\downarrow$} & \multicolumn{2}{c}{Coverage $(\to 90\%)$} \\
& & Linear & Nonlinear & Linear & Nonlinear & Linear & Nonlinear & Linear & Nonlinear & Linear & Nonlinear \\
\midrule
200 & PerFL-RSR & \textbf{1.08} & 5.41 & -- & -- & -- & -- & \textbf{3.30} & 7.19 & 90.2 & 90.3 \\
 & Ditto & 1.11 & 1.60 & 0.41 & 0.38 & 0.29 & 0.55 & 3.37 & 4.03 & 90.1 & 90.0 \\
 & PFD & 1.10 & \textbf{1.46} & \textbf{0.22} & \textbf{0.29} & \textbf{0.24} & \textbf{0.50} & 3.35 & \textbf{3.79} & 90.1 & 90.0 \\
\midrule
500 & PerFL-RSR & 1.08 & 5.38 & -- & -- & -- & -- & 3.30 & 7.15 & 90.2 & 90.3 \\
 & Ditto & \textbf{1.04} & \textbf{1.21} & 0.25 & 0.33 & 0.19 & \textbf{0.39} & \textbf{3.27} & \textbf{3.49} & 90.2 & 90.2 \\
 & PFD & 1.05 & 1.31 & \textbf{0.18} & \textbf{0.22} & \textbf{0.16} & \textbf{0.39} & \textbf{3.27} & 3.58 & 90.2 & 90.0 \\
\midrule
1000 & PerFL-RSR & \textbf{1.02} & 5.39 & -- & -- & -- & -- & \textbf{3.22} & 7.18 & 90.1 & 90.3 \\
 & Ditto & 1.03 & \textbf{1.13} & 0.24 & 0.30 & 0.14 & 0.33 & 3.23 & \textbf{3.35} & 90.1 & 90.0 \\
 & PFD & 1.03 & 1.21 & \textbf{0.16} & \textbf{0.20} & \textbf{0.13} & \textbf{0.29} & 3.24 & 3.42 & 90.1 & 90.0 \\
\bottomrule
\end{tabular}
}
\end{table}

\begin{table}[htbp]
\centering
\caption{Example~4: conformal prediction for the two-dimensional conditional mixture distribution. Coverage and mean prediction set area are first averaged over clients within each repetition. Entries report means; the corresponding standard deviations are reported in Supplementary Table~A.4.}
\label{tab:conditional-mixture-conformal}
\begin{tabular}{ccccccc}
\toprule
Method & \multicolumn{3}{c}{Coverage $(\to 90\%)$} & \multicolumn{3}{c}{Mean area (Size) $\downarrow$} \\
 & $n=200$ & $n=500$ & $n=1000$ & $n=200$ & $n=500$ & $n=1000$ \\
\midrule
PerFL-RSR & 90.1 & 90.2 & 90.2 & 34.53 & 37.18 & 38.20 \\
Ditto & 90.2 & 90.3 & 90.1 & 31.51 & 30.44 & 29.95 \\
PFD & 90.2 & 90.1 & 90.1 & \textbf{10.20} & \textbf{9.58} & \textbf{9.38} \\
\bottomrule
\end{tabular}
\end{table}

\begin{figure}[!htbp]
\centering
\includegraphics[width=\linewidth]{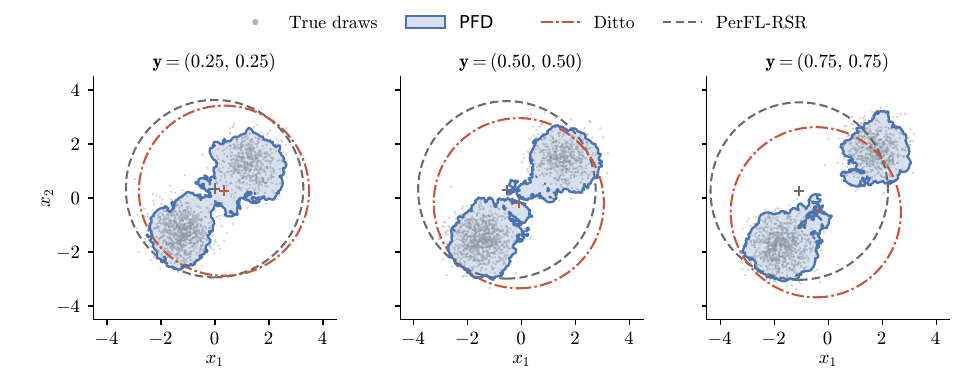}
\caption{Example~4: 90\% split conformal prediction sets for client $k=1$ at $n=200$. Grey points are draws from the true conditional distribution at the displayed conditioning values. The shaded region is the set of PFD; the circles are the residual-based sets of Ditto and PerFL-RSR, with $+$ marking their fitted conditional means.}
\label{fig:conformal_comparison}
\end{figure}
Tables~\ref{tab:distributional-regression} and~\ref{tab:conditional-mixture-conformal} show that performance depends on the prediction target and regression specification. In the linear model of Example~3, PFD's mean PredMSE and interval length are within $3\%$ and $2\%$, respectively, of both regression baselines. In the nonlinear model, PFD has the lowest mean PredMSE at $n=200$, but its values at $n=500$ and $n=1000$ are about $8\%$ and $7\%$ higher than Ditto's. On average, its intervals are shorter than Ditto's at $n=200$ and longer at the two larger sample sizes. PFD has lower mean log-ratio variance error than Ditto in all six settings, with reductions of approximately $24\%$--$46\%$, and lower mean quantile error in five settings. These two metrics are not reported for PerFL-RSR. In the nonlinear model, PFD has substantially lower PredMSE and shorter intervals than PerFL-RSR. Across both examples, the reported mean conformal coverages range from $90.0\%$ to $90.3\%$. Example~4 illustrates the benefit of learning the full conditional distribution. The true conditional distribution has two modes, and the prediction sets of PFD in Figure~\ref{fig:conformal_comparison} follow both of them. In contrast, the residual-based sets of Ditto and PerFL-RSR are by construction discs centred at fitted means, which do not reflect the bimodal shape.

\section{Real data application}
\label{sec:real-ecg}
This application evaluates client-specific generation in a heterogeneous, low-resource biomedical setting. We compare PFD with local diffusion models trained on the same observations and assess generated ECGs against held-out records from each client.

\begin{figure}[!t]
\centering
\includegraphics[width=0.98\textwidth]{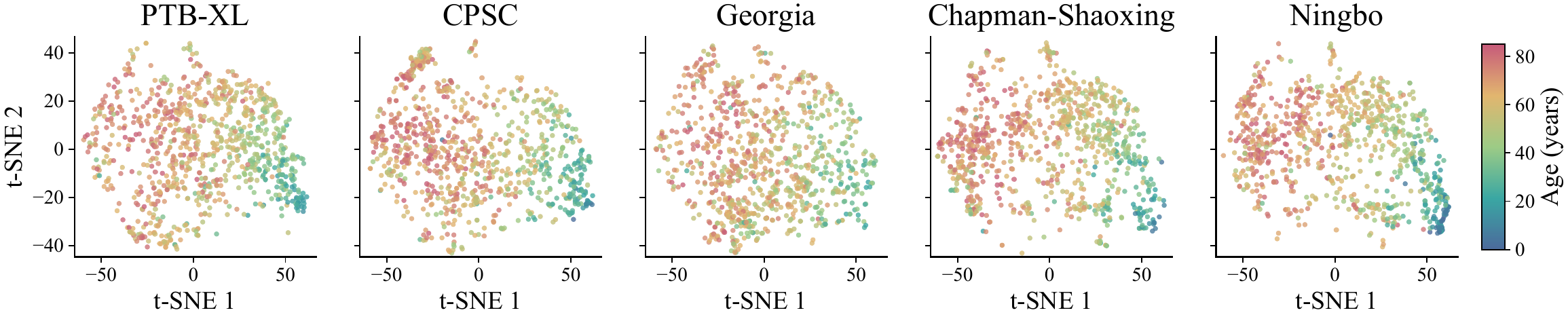}
\caption{Clientwise t-SNE visualization of real ECGs. Each panel corresponds to one source/client, and each point is coloured by age.}
\label{fig:ecg_real_tsne}
\end{figure}

We apply PFD to ECG waveform generation conditional on age using the public PhysioNet/Computing in Cardiology Challenge 2021 data \citep{reyna2021willTwoDo,reyna2020physionetChallenge}. The database combines 12-lead ECG records and patient metadata from multiple institutions. We treat PTB-XL, CPSC, Georgia, Chapman-Shaoxing, and Ningbo as five clients. These sources share broad ECG structure but differ in acquisition protocols, patient populations, and waveform morphology, and hence provide a natural setting with heterogeneous clients.
Let \({X}\in\mathbb R^{8\times 1000}\) denote the processed ECG waveform, let \(Y\) denote age, and let \(Z\in[K]\), with \(K=5\), denote the client. The target for client \(k\) is the conditional law \(\mathcal L({X}\mid Y=y,Z=k)\).
Each ECG is resampled to 100 Hz, truncated to its first 10 seconds, and converted to an eight-lead representation. Waveforms are standardized and age is normalized. The five source datasets contain 87,663 ECG records in total. To reflect a low-resource setting, each client uses 250 ECG records for training.
Figure~\ref{fig:ecg_real_tsne} shows age-related features of real ECG records in a two-dimensional t-distributed stochastic neighbour embedding (t-SNE) display. The five panels show similar age patterns, while the regions where the records concentrate vary across clients.

We compare PFD with Local diffusion on identical client data. For each client, Local trains a separate conditional generator on the same 250 records used by PFD. Both methods use the same one-dimensional U-Net backbone.
PFD
uses an 8-dimensional client embedding.
Further architecture and optimization details are provided in the Supplementary Material, Section~A.3.
We generate ECGs using a 50-step DPM-Solver-type sampler \citep{lu2022dpmsolver}. For each client, the evaluation compares 880 real test ECGs with 880 generated ECGs. We repeat the experiment 10 times.
Let \(\phi({X})\in\mathbb R^{128}\) denote the features extracted by a pretrained ECG age regressor. For each client, ECG-FID is the squared Fr\'echet distance between Gaussian approximations to the real and generated feature distributions:
\[
\mathrm{ECG\mbox{-}FID}
=
\|\widehat{{\mu}}_{\rm real}-\widehat{{\mu}}_{\rm gen}\|_2^2
+
\operatorname{tr}\!\left\{
\widehat{{\Sigma}}_{\rm real}
+\widehat{{\Sigma}}_{\rm gen}
-2\left(
\widehat{{\Sigma}}_{\rm real}^{1/2}
\widehat{{\Sigma}}_{\rm gen}
\widehat{{\Sigma}}_{\rm real}^{1/2}
\right)^{1/2}
\right\},
\]
where \((\widehat{{\mu}}_{\rm real},\widehat{{\Sigma}}_{\rm real})\) and \((\widehat{{\mu}}_{\rm gen},\widehat{{\Sigma}}_{\rm gen})\) are the empirical feature means and covariances. Gaussian kernel MMD\({}^2\) is the empirical squared maximum mean discrepancy between the two feature samples, and sliced \(W_1\) averages one-dimensional Wasserstein distances over fixed projection directions. Following \citet{naeem2020reliable}, feature coverage is defined as
\[
\operatorname{Coverage}
=\frac{1}{n_{\rm real}}\sum_{i=1}^{n_{\rm real}}
\mathbb I\!\left\{
\min_{1\le j\le n_{\rm gen}}
\|\phi({x}_i^{\rm real})-\phi({x}_j^{\rm gen})\|_2\le r_i
\right\},
\]
where \({x}_i^{\rm real}\) and \({x}_j^{\rm gen}\) are the real and generated ECGs, \(n_{\rm real}=n_{\rm gen}=880\), and \(r_i\) is the distance from \(\phi({x}_i^{\rm real})\) to its fifth nearest neighbour among the remaining real features.

\begin{table}[!t]
\centering
\caption{Generation quality and feature coverage in the ECG comparison of PFD and Local at five clients. For each client, the comparison uses 880 real test ECGs and 880 generated ECGs, with the same ages used as conditions for both methods. Entries report means; the corresponding standard deviations are reported in Supplementary Table~A.5.}
\label{tab:ecg_five_client_quality_local_fed}
\resizebox{\textwidth}{!}{
\begin{tabular}{lcccccccc}
\toprule
& \multicolumn{2}{c}{Feature coverage \(\uparrow\)}
& \multicolumn{2}{c}{ECG-FID \(\downarrow\)}
& \multicolumn{2}{c}{MMD\({}^2\) \(\downarrow\)}
& \multicolumn{2}{c}{Sliced \(W_1\) \(\downarrow\)} \\
\cmidrule(lr){2-3}
\cmidrule(lr){4-5}
\cmidrule(lr){6-7}
\cmidrule(lr){8-9}
Client
& Local & PFD
& Local & PFD
& Local & PFD
& Local & PFD \\
\midrule
PTB-XL
& 0.890 & \textbf{0.919}
& 2.531 & \textbf{1.492}
& 0.0077 & \textbf{0.0049}
& 0.0609 & \textbf{0.0512} \\
CPSC
& 0.871 & \textbf{0.879}
& 1.323 & \textbf{0.642}
& 0.0092 & \textbf{0.0064}
& 0.0548 & \textbf{0.0444} \\
Georgia
& 0.885 & \textbf{0.887}
& 1.472 & \textbf{0.773}
& 0.0090 & \textbf{0.0073}
& 0.0515 & \textbf{0.0469} \\
Chapman-Shaoxing
& \textbf{0.911} & 0.903
& \textbf{0.441} & 0.447
& 0.0061 & \textbf{0.0038}
& 0.0416 & \textbf{0.0336} \\
Ningbo
& 0.899 & \textbf{0.913}
& 0.819 & \textbf{0.516}
& 0.0064 & \textbf{0.0031}
& 0.0449 & \textbf{0.0344} \\
\midrule
Macro average
& 0.891 & \textbf{0.900}
& 1.317 & \textbf{0.774}
& 0.0077 & \textbf{0.0051}
& 0.0507 & \textbf{0.0421} \\
\bottomrule
\end{tabular}
}
\end{table}

In Table~\ref{tab:ecg_five_client_quality_local_fed}, PFD has lower mean MMD\({}^2\) and sliced \(W_1\) than Local for every client, and lower mean ECG-FID and higher mean feature coverage for four of the five clients. At the macro level, ECG-FID decreases from $1.317$ to $0.774$, MMD\({}^2\) from $0.0077$ to $0.0051$, and sliced \(W_1\) from $0.0507$ to $0.0421$, while feature coverage increases from $0.891$ to $0.900$.

\section{Concluding remarks}
\label{sec:conclusion}
PFD estimates client-specific distributions through a shared diffusion model conditioned on location identity and additional covariates. Federated updates jointly train the backbone and local embeddings. Fixing the location label selects the generator of the corresponding client; mixing these generators with the conditional client probabilities targets the pooled distribution.

The joint oracle inequality separates compatibility, pooled estimation, local adaptation and optimization errors. Federated and centralized fitting of PFD share all statistical terms of this bound and retain their own optimization gaps. For the structured nonparametric model with known blocks and private centres, the constrained softmax fit estimates the shared component from all $N$ observations. For balanced clients, Theorem~\ref{thm:concrete-mixture} bounds its total error at client $k$ by order $N^{-(2\alpha+2)/(2\alpha+d_s)}+1/n_k$, up to logarithmic factors and optimization error. By contrast, no estimator based on the data of client $k$ alone can attain a worst-case error of smaller order than $n_k^{-(2\alpha+2)/(2\alpha+d_s)}$. Sharing therefore improves the rate of each client's total error when $K$ grows polynomially with the local sample size, despite persistent client differences. Under the reverse-process assumptions, score accuracy yields a generation bound that also includes initialization, early stopping and sampler errors.

The simulations show lower mean client-averaged discrepancies in almost all unconditional comparisons with local-only diffusion, pooled discrepancies comparable to those of a centrally trained model, distributional gains over Ditto in conditional variance and quantile estimation, and prediction sets that follow the bimodal shape of a conditional mixture. The ECG study shows lower mean MMD$^2$ and sliced $W_1$ in feature space at every client, and better ECG-FID and feature coverage at four of five clients.

Open questions include adaptive selection of compatible clients, learning the shared structure, sharp lower bounds for general networks, and guarantees on optimization and sampler errors for the implemented networks.

\section*{Acknowledgements}
The authors used Claude and ChatGPT for language polishing, programming assistance and proof checking, and take full responsibility for the content of the article.

\bibliographystyle{abbrvnat}
\bibliography{ref}

\end{document}